\documentclass[12pt]{article}
\usepackage[utf8]{inputenc}
\usepackage{bbm,bm,ragged2e,mathrsfs,amsfonts,float,amsthm,epsfig,rotating,amssymb,amsmath,latexsym,graphicx,caption,subcaption,multirow,booktabs,natbib,comment,xcolor,diagbox,tabularx,algorithmicx,multibib,endnotes,psfrag,epsf,enumerate,url,adjustbox,geometry}

\usepackage[ruled,vlined]{algorithm2e}

\usepackage[titletoc]{appendix}
\bibpunct{(}{)}{;}{a}{,}{,}
\newcites{New}{References}

\renewcommand{\baselinestretch}{1.3}

\newtheorem{definition}{Definition}
\newtheorem{assumption}{Assumption}
\newtheorem{theorem}{Theorem}
\newtheorem{proposition}{Proposition}

\newtheorem{lemma}{Lemma}
\newtheorem{coro}{Corollary}

\newcommand{\RN}[1]{%
  \textup{\uppercase\expandafter{\romannumeral#1}}%
}

\def\eop{\hfill $\Box$ \\ }
\def\proof{\noindent{\sc{Proof. \ }}}
\def\nano{\scriptscriptstyle}
\newcommand\hi[1]{^{#1}}
\newcommand\lo[1]{_{\nano  #1}}

\newcommand\inv{\hi{\nano -1}}

\newcommand\ca[1]{{\cal{#1}}}
\newcommand\scr[1]{{\mathscr{#1}}}

\def\ker{\mathrm{ker}}

\def\cspan{\overline{\mathrm{span}}}
\def\argmin{\mathrm{argmin}}
\def\real{\mathbb R}

\newcommand\independent{\protect\mathpalette{\protect\independentT}{\perp}}
\def\independentT#1#2{\mathrel{\rlap{$#1#2$}\mkern2mu{#1#2}}}

\begin{document}

\def\spacingset#1{\renewcommand{\baselinestretch}%
{#1}\small\normalsize} \spacingset{1}

  \title{\Large\bf Nonparametric Graphical Models for Distributional Random Objects}
  \author{Dianjun Lin$^\dagger$, Kuang-Yao Lee$^\ddagger$, Qi Zhang$^\dagger$, Bing Li$^\dagger$, and Lingzhou Xue$^\dagger$\thanks{Corresponding author. Email: \texttt{lzxue@psu.edu}}\\[0.5em]
{$^\dagger$Department of Statistics, The Pennsylvania State University}\\
{$^\ddagger$Department of Statistics, Operations, and Data Science, Temple University}}
  \date{}
  \maketitle

\bigskip
\begin{abstract}
We propose the distributional additive semigraphoid model (DASG), a nonparametric framework for graphical modeling of random distributions on function spaces, motivated by resting-state functional magnetic resonance imaging (rsfMRI). In this setting, existing functional graphical models often summarize each region of interest by its mean signal trajectory, thereby discarding within-region variability and distributional features beyond the mean. Our approach instead treats each node as a random probability measure on a function space and employs a two-layer kernel construction. The first layer represents each distribution through its kernel mean embedding in a reproducing kernel Hilbert space, while the second layer enables the modeling of additive conditional dependence through nonlinear features of the embedded distributions. We introduce the mean additive precision operator (MAPO) and establish that, under suitable conditions, its vanishing off-diagonal blocks characterize additive conditional independence among distribution-valued nodes. We develop estimation and graph recovery procedures and derive uniform error bounds that account for both between-subject and within-distribution sampling. We establish a convergence rate for the MAPO estimator and graph-selection consistency while allowing the number of nodes to increase with the number of subjects. Simulations demonstrate the advantages of our approach over existing functional graphical models when dependence is encoded in distributional features beyond regional means. An application to the ADHD-200 rsfMRI dataset identifies group-specific connectivity patterns distinct from those obtained using regional mean trajectories.
\end{abstract}

\noindent%
{\it Keywords:} Additive conditional independence; Kernel mean embedding; Precision operator; Reproducing kernel Hilbert space; Brain connectivity.

\section{Introduction}
Modern applications increasingly generate observations in the form of
probability distributions, covariance matrices, networks, and points on
manifolds. Such observations, collectively termed \emph{random objects}, take values in general metric spaces that need not have a vector space structure. As a result, operations underlying many statistical methods, including
addition, scalar multiplication, and linear projection, may not be intrinsically defined. These data are now routinely encountered across diverse scientific fields: in neuroimaging, where subject-level connectivity is summarized by correlation matrices; in computational biology, where cell populations are represented as distributions over expression profiles; and in economics, where income and price data are analyzed as distributions.

Much of the literature on random objects builds on the Fr\'echet mean
\citep{frechet1948elements}, which, when it exists, generalizes the expectation as the minimizer of the expected squared distance to the random object. Building on this idea, \citet{petersen2019frechet}
introduced Fr\'echet regression to relate a metric-space-valued response
to Euclidean predictors. Subsequent developments include sufficient
dimension reduction \citep{ying2022frechet, zhang2024dimension,
zhang2024nonlinear}, nonlinear regression
\citep{bhattacharjee2025nonlinear}, and additive formulations
\citep{yang2026variable, choi2026additive}, as well as regression in the
2-Wasserstein space of distributions \citep{chen2023wasserstein}.
The Wasserstein setting has attracted particular attention because its
geodesic structure supports analogues of linear methods and, in suitable
settings, computationally efficient procedures
\citep{bigot2017geodesic, seguy2018large, panaretos2019statistical}.
Intrinsic methods have also been developed for principal component
analysis of distribution-valued processes \citep{zhou2026functional}.
These approaches primarily study location, regression, or modes of
variation.

\begin{figure}
    \centering
    \includegraphics[width=0.45\textwidth]{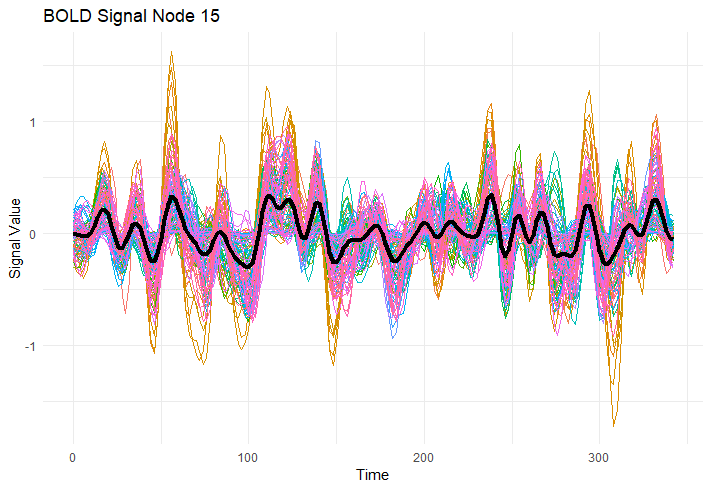}
    \includegraphics[width=0.45\textwidth]{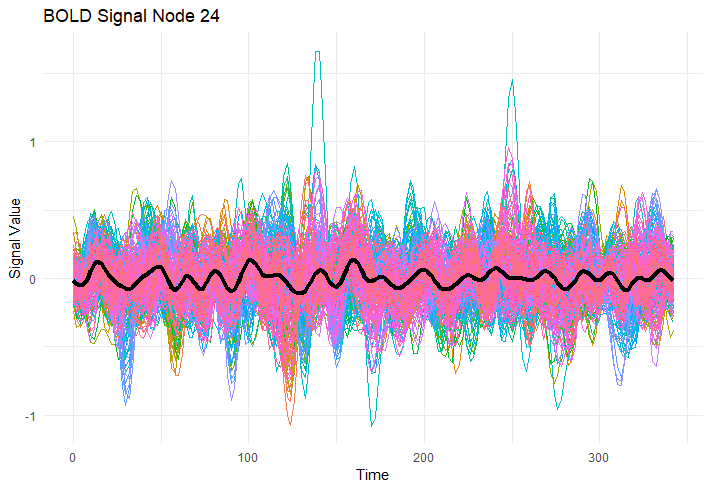}
    \caption{Voxel-wise BOLD signals for ROI 15 (Inferior Temporal Gyrus, posterior division) and ROI 24 (Occipital Pole) based on the CC200 atlas \citep{craddock2012whole}. The panels are labeled Node 15 and Node 24, respectively. Each colored curve is the BOLD signal of one voxel, and the solid black curve is their average; time is measured in seconds. The vertical scales differ between the two panels.}
    \label{fig:visual_voxel_signal}
\end{figure}

We consider a related problem: characterizing the dependence structure among object-valued variables without distinguishing between predictors and responses. Our motivation comes from resting-state functional magnetic resonance imaging
(rsfMRI), where a central objective is to characterize interregional dependence
in spontaneous neural activity. A common approach summarizes each region of interest (ROI) by the mean blood-oxygen-level-dependent (BOLD) signal across its voxels at each time point and uses the resulting curves as nodes in a functional graphical model \citep{qiao2019functional, li2018nonparametric}. This averaging can obscure substantial variation within a region. Figure~\ref{fig:visual_voxel_signal} illustrates this issue for ROI 15 (inferior temporal gyrus) and ROI 24 (occipital pole). In ROI 15, the voxel-level signals fluctuate together, and the mean trajectory follows their shared fluctuations. In ROI 24, the signals are less synchronized, and the mean trajectory is nearly flat despite substantial fluctuations in individual voxel signals. In neither region does the mean alone describe how the spread across voxels changes over time. This motivates representing each ROI, for each subject, by the distribution of its voxel-level signal curves.

Undirected graphical models encode the dependence structure among variables: each node represents a variable, and a missing edge denotes conditional independence given the remaining variables \citep{lauritzen1996graphical}. Under Gaussian or Gaussian copula models, the graphical structure can be estimated by the sparsity pattern of the precision matrix
\citep{meinshausen2006high, yuan2007model, friedman2008sparse,liu2012high,xue2012regularized,zhang2024copula}. Graphical modeling has also been extended to function-valued nodes. 
\citet{zhu2016bayesian} and \citet{qiao2019functional} developed functional
Gaussian graphical models. \citet{li2018nonparametric} introduced a nonparametric functional graphical model based on additive conditional independence,
and \citet{solea2022copula} relaxed Gaussianity through a copula construction. \citet{zapata2022partial} introduced partial separability to render the
functional precision operator well-defined. In these functional models, each node represents a random function, and an operator on a linear space encodes dependence among the nodes. However, distributional random objects admit no such space, and graphical models for distribution-valued nodes remain largely unaddressed.

Recent work has begun to extend graphical modeling to
distribution-valued nodes. \citet{wu2026distribution}
represented each univariate distribution through its median
and log quantile-density function and combined the resulting
location and shape graphs. \citet{wen2026distributional}
developed a Bayesian model for multivariate distributions
using finite mixtures whose component parameters are
shared across subjects at each node. Their model places
a Gaussian graphical model on transformed mixing weights
and propagates uncertainty in the distributional
representations into graph inference. These formulations
concern distributions of scalar or finite-dimensional
vector observations.

In contrast, in our motivating rsfMRI application, each subject--region pair is represented by a probability distribution on an infinite-dimensional space of voxel-level signal curves. To accommodate such distribution-valued nodes, we propose the distributional additive semigraphoid model (DASG). We use kernel mean embeddings to represent these distributions without relying on univariate quantile
representations or a prescribed finite-mixture family.
We then define an additive conditional independence (ACI)
graph on distribution-valued nodes through nonlinear
functions of their embeddings.

The proposed DASG is built on a two-layer kernel construction. The first layer represents each distribution by its kernel mean embedding in a reproducing kernel Hilbert space (RKHS) \citep{muandet2017kernel}. With a characteristic kernel, this population embedding is injective and therefore preserves the distributional information without requiring a parametric representation or a finite-dimensional truncation. The second layer places a kernel on the embedded distributions, allowing additive dependence to be modeled through nonlinear distributional features. The resulting mean additive precision operator (MAPO) extends the functional additive precision operator of \citet{li2018nonparametric} to distribution-valued nodes. Under the assumptions of Theorem~\ref{thm1_aci}, two nodes are additively conditionally independent given the remaining nodes if and only if the corresponding off-diagonal block of the MAPO vanishes. This equivalence identifies the ACI graph at the population level.

We develop three procedures for estimating this graph: (i) Hard Thresholding of the Hilbert--Schmidt norms of the off-diagonal MAPO blocks; (ii) distributional neighborhood selection based on the mean additive regression operator (MARO), which estimates each node's neighborhood by additive regression; and (iii) a mean graphical lasso procedure (MGLASSO) that uses the mean additive correlation operator and imposes blockwise sparsity. Hard Thresholding targets the MAPO edge set directly, whereas MARO and MGLASSO use finite-dimensional approximations of the node representations. All three procedures accommodate the nested sampling structure, in which the distribution associated with each subject--region pair is observed only through a finite sample of voxel-level signal curves.

Having described the population characterization and estimation procedures, we further address two fundamental challenges posed by finitely sampled distributions on a function space. First, existing distributional graphical models rely on either univariate quantile-based representations \citep{wu2026distribution} or finite-mixture representations with shared component parameters \citep{wen2026distributional}. These constructions are not tailored to our setting, in which each node is represented by a distribution of entire curves on an infinite-dimensional function space. Our approach instead uses kernels on the curve space and on the resulting mean embeddings, thereby avoiding both univariate quantile representations and a prescribed finite-mixture family. Second, because each node distribution is observed only through a finite sample, sampling error arises both across subjects and within subject--region pairs and must be controlled as it propagates through the nonlinear second-layer kernel and the regularized MAPO estimator. Let $n$ denote the number of subjects, $p$ the number of regions, and $N_{\min}$ the minimum number of voxel-level signals over all regions. Uniformly over these pairs, within-region sampling contributes an error term of order $\{\log(np)/N_{\min}\}^{1/2}$, in addition to the between-subject term $(\log p/n)^{1/2}$. We control the propagation of empirical mean embedding error through the second-layer kernel using a Lipschitz bound that is uniform over the underlying distributions.

Beyond accommodating distributions on an infinite-dimensional curve space, our framework provides statistical guarantees that explicitly account for this two-level sampling structure while allowing the number of nodes to increase with the number of subjects, whereas existing distributional graphical modeling approaches do not provide analogous convergence-rate and graph-selection consistency guarantees that explicitly account for finite within-distribution sampling. Balancing the between-subject and within-region sampling errors with regularization bias yields a convergence rate for the MAPO estimator while allowing $p$ to grow with $n$. When $N_{\min} \propto n^{\pi_N}$, the polynomial exponent in this rate depends on $\pi_N$ through $\pi_N \wedge 1$. Thus, once $N_{\min}$ grows at least as fast as $n$, within-region sampling no longer affects the polynomial order of the convergence rate. Under the stated regularity and minimum-signal conditions, an appropriately chosen threshold recovers the true ACI graph with probability tending to one while permitting $p$ to grow at an admissible polynomial rate in $n$.

We also provide tuning procedures based on generalized cross-validation and stability selection. In our simulations, DASG recovers edges associated with dispersion that functional graphical models based on regional means fail to detect. In the rsfMRI application, it selects group-specific edge patterns that differ from those obtained using regional means, suggesting that distribution-valued regional representations retain information that regional means do not.

The remainder of the paper is organized as follows. Section~\ref{sec:methodology} introduces the DASG model, constructs the nested RKHSs, and defines the MAPO. Section~\ref{sec:estimation} presents the three estimation procedures and discusses parameter selection. Section~\ref{sec:theory} establishes the asymptotic properties of the thresholding estimator. Section~\ref{sec:simulation} reports simulation results, and Section~\ref{sec:application} presents an application to resting-state fMRI data. Section~\ref{sec:conclusion} concludes. The Supplementary Material contains the proofs and additional technical and numerical results.

\section{Methodology}\label{sec:methodology}

\subsection{Distributional Additive Semigraphoid Model}
We first extend additive conditional independence (ACI) to distribution-valued random variables and formulate the distributional additive semigraphoid model (DASG), which encodes additive conditional dependence through a characteristic family.

Let \((\Omega, \mathcal{F}, P)\) be a probability space, and let \(T \subseteq \mathbb{R}\) denote a compact time interval. We consider \(p \in \mathbb{N}\) functional components, each taking values in a separable Hilbert space of real-valued functions on \(T\). Specifically, for each \(j = 1, \ldots, p\), let \(\mathcal{H}_j\) denote a separable Hilbert space consisting of \(\mathbb{R}\)-valued functions on \(T\), equipped with the inner product \(\langle \cdot, \cdot \rangle_{\mathcal{H}_j}\). We do not require all \(\mathcal{H}_j\) to be identical; each component is allowed to have its own functional representation and smoothness structure. The Borel $\sigma$-field on $\mathcal{H}_j$ is denoted by $\mathrm{B}(\mathcal{H}_j)$, and $\Omega_j = \mathcal{P}(\mathcal{H}_j)$ represents the set of Borel probability measures on $(\mathcal{H}_j, \mathrm{B}(\mathcal{H}_j))$.

Define the Cartesian product $\Omega_X = \Omega_1 \times \Omega_2 \times \cdots \times \Omega_p$, equipped with the $\sigma$-field $\mathcal{F}_X = \mathrm{B}(\Omega_1) {\otimes} \cdots {\otimes} \mathrm{B}(\Omega_p)$, where each $\Omega_j$ is equipped with the weak topology and $\mathrm{B}(\Omega_j)$ denotes its Borel $\sigma$-field. Let \(X = (X^1, \dots, X^p)^\top: (\Omega, \mathcal{F}) \to (\Omega_X, \mathcal{F}_X)\) be a measurable random element, where each \(X^j\) takes values in \(\Omega_j = \mathcal{P}(\mathcal{H}_j)\). We refer to \(X\) as a \emph{random distribution} vector—that is, a \(p\)-dimensional random element whose coordinates are distribution-valued random variables. We denote the distribution of $X$ by $P_X$ and that of $X^j$ on $\Omega_j$ by $P_j$. This setting aligns with applications in resting-state fMRI, where \(T\) represents the scan duration, each \(X^j\) models the distribution of BOLD signals in brain region \(j\), and the observed data for region \(j\) consist of functional samples \(\{f^j(t)\} \subseteq \mathcal{H}_j\).

\def\aindep{\independent\lo {\!\!\!\mathrm A}\, }
\def\cond{\,|\,}

We first generalize the notion of ACI introduced by \citet{li2014additive} to the setting where the input consists of random distributions taking values in the product space \(\Omega_X\). For each \(j = 1, \ldots, p\), let \(L^2(P_j)\) denote the space of real-valued measurable functions \(f: \Omega_j \to \mathbb{R}\) such that \(\mathbb{E}[f(X^j)^2] = \int_{\Omega_j} f^2 \,dP_j < \infty.\) {Similarly, $L^2(P_X)$ denotes the space of real-valued measurable functions on $\Omega_X$ that are square-integrable under $P_X$.} For two subsets \(\mathscr{A}\) and \(\mathscr{A}'\) of \(L^2(P_X)\), we say \(\mathscr{A}\) and \(\mathscr{A}'\) are uncorrelated (denoted \(\mathscr{A} \independent \mathscr{A}'\)) if \( \mathrm{Cov}(\phi, \psi) = 0 \text{ for all } \phi \in \mathscr{A}, \psi \in \mathscr{A}'\), where the covariance is defined as
\(
\mathrm{Cov}(\phi, \psi) = \int_{\Omega_X} (\phi - \mu_\phi)(\psi - \mu_\psi) \,dP_X,
\)
with \(\mu_\phi = \int_{\Omega_X} \phi \,dP_X\) and \(\mu_\psi = \int_{\Omega_X} \psi \,dP_X\). Given this, the orthogonal complement of \(\mathscr{A}'\) in \(\mathscr{A}\) is defined as
\(
\mathscr{A} \ominus \mathscr{A}' := \left\{ f \in \mathscr{A} : \mathrm{Cov}(f, \phi) = 0 \quad \text{for every} \quad \phi \in \mathscr{A}' \right\}
\).
Now consider a subvector \(U = (U^1, \dots, U^r)^\top\) of \(X = (X^1, \dots, X^p)^\top\), where each \(U^k = X^{j_k}\) for some index \(j_k \in \{1, \dots, p\}\). Let \(\mathrm{index}(U) = \{j_1, \dots, j_r\}\) denote the set of indices in \(X\) corresponding to the components of \(U\). For each \(j \in \{1, \dots, p\}\), let \(\mathscr{A}_{X^j}\) denote a subspace of \(L^2(P_j)\). For simplicity, we write \(\mathscr{A}_j := \mathscr{A}_{X^j}\) throughout the remainder of the paper. Accordingly, for a subvector \(U\) with \(\mathrm{index}(U) = \{j_1, \dots, j_r\}\), we define the corresponding function class as
\(\mathscr{A}_U := \mathscr{A}_{j_1} + \cdots + \mathscr{A}_{j_r}.\) Throughout, all covariances and orthogonality relations in Definition~\ref{def:aci} below are understood with respect to the joint law $P_X$ of $X$ on $\Omega_X$; in particular, each $\mathscr{A}_j \subseteq L^2(P_j)$ is regarded as a subspace of $L^2(P_X)$ via the coordinate projection $X \mapsto X^j$, so that covariances between elements of different $\mathscr{A}_j$'s are well defined.

\begin{definition}\label{def:aci}
    Let $U$, $V$, and $W$ be subvectors of $X$. We say that vectors of random distributions $U$ and $V$ are additively conditionally independent, given $W$, with respect to $\scr A \lo 1, \ldots, \scr A \lo p$ if and only if $\scr A\lo {U\cup W}\ominus \scr A\lo {W} \independent \scr A\lo{V\cup W}\ominus \scr A\lo{W}.$
    This relation is denoted by $U\independent\lo {\!\!\!\mathcal A\, } V\, |\, W$, and the set $\{\scr A \lo 1, \ldots, \scr A \lo p \}$ is called the characteristic family of this relation.
\end{definition}
This extends the concept of ACI from random vectors \citep{li2014additive} and random functions \citep{li2018nonparametric} to random objects defined in a general topological space. ACI is a different relation from conditional independence, and the two do not coincide in general; for random vectors with a Gaussian copula, \citet{li2014additive} show that ACI with respect to the spans of the copula transformations is equivalent to conditional independence, and that ACI with respect to the full $L^2$ spaces implies it. ACI does not rely on such distributional assumptions: it is justified as a criterion for constructing graphs regardless of its relation with conditional independence, because it satisfies the semigraphoid axioms \citep{li2018nonparametric}. For random vectors and random functions, ACI satisfies the four axioms of a semigraphoid that characterize the relation of separation, shared by conditional independence \citep{pearl1987logic, pearl1989conditional}. The same conclusion holds in our distribution-valued setting: the semigraphoid axioms depend only on the bilinear structure of the covariance and the $L^2(P_X)$ inner product used to define $\ominus$ and $\independent$, and not on whether the coordinates of $X$ are vectors, functions, or probability measures. Consequently, the proof of \citet{li2014additive} carries over verbatim once each $\mathscr{A}_j$ is taken as a subspace of $L^2(P_X)$.
\begin{definition}
    Let $X = (X^1, \ldots,X^p) {^\top}$ be a random distribution vector with each $X^j$ taking values in $\Omega_j$. We say that $X$ follows a distributional additive semigraphoid model (DASG) with respect to a graph $\ca G = (V, \mathrm{E})$ if and only if
       $ X\hi j\independent\lo {\!\!\!\mathcal A\, } X\hi k \cond X\hi{-(j, k)}, \text{ for all } (j,k) \notin \mathrm{E}$, where $X^{-(j,k)}$ is obtained from $X$ by removing $X^j$ and $X^k$. Here, the vertex set \(V = \{1, \dots, p\}\) indexes the components \(\{X^1, \ldots, X^p\}\), and the edge set \(\mathrm{E} \subseteq V \times V\) encodes additive conditional dependence among them. If $X$ satisfies this model, we write $X\sim DASG(\ca G)$.
\end{definition}

The structure of the DASG is closely related to the choice of the characteristic family $\{\scr A\lo j\}\lo{j=1}\hi p$ of the ACI. Even for rich characteristic families, ACI and conditional independence can differ, so we use ACI as a criterion for constructing graphs in its own right, justified by the semigraphoid axioms, rather than as a surrogate for conditional independence.

\subsection{Mean Additive Precision Operator}\label{sec:mapo}
Now, we characterize additive conditional independence among distribution-valued random elements through a hierarchy of RKHSs. We first introduce \emph{additively nested Hilbert spaces}, constructed via kernel mean embeddings, and then define the \emph{Mean Additive Precision Operator} (MAPO), which generalizes classical precision operators to the space of distribution embeddings and encodes the ACI structure underlying the observed distributions.

\textbf{Additively Nested Hilbert Spaces via Kernel Mean Embeddings.}
Summarizing each distribution by its mean or variance discards higher-order moments, multimodality, and tail behavior, any of which may carry the dependence of interest. We therefore represent distributions in two layers. The first layer is the kernel mean embedding, which maps each distribution into an RKHS \(\mathfrak{M}\); under a characteristic kernel this map is injective, so no distributional information is lost, and inner products and projections become available. The embedding alone, however, does not provide a sufficiently rich function class to define ACI: the functions $X \mapsto \langle g, m(X)\rangle_{\mathfrak M} = \int g \, dX$, $g \in \mathfrak M$, are linear in the distribution, so that features depending on it nonlinearly, such as its variance, are not directly represented. The second layer therefore places a kernel on the embedded distributions, inducing an RKHS over \(\mathcal{P}(\mathcal{H})\) that captures nonlinear dependence and serves as the characteristic family.

For each \( i \in [p] \), where $[p] = \{1, \ldots, p\}$, let \( \kappa_i: \mathcal{H}_i \times \mathcal{H}_i \to \mathbb{R} \) be a reproducing kernel, such as the Gaussian radial basis function (RBF) kernel \( \kappa_i(f, g) = \exp(-\varrho_i \|f - g\|_{\mathcal{H}_i}^2) \) with bandwidth \( \varrho_i > 0 \). For notational simplicity, we assume that \( \mathcal{H}_1 = \cdots = \mathcal{H}_p := \mathcal{H} \) and \( \kappa_1 = \cdots = \kappa_p := \kappa \). The kernel \( \kappa \) induces the RKHS $\mathfrak{M} = \cspan \{\kappa(\cdot, f) : f \in \mathcal{H}\}$, and the kernel mean embedding of a distribution \( X^i \in \Omega_i = \mathcal{P}(\mathcal{H}_i) \) is
\begin{align*}
    m: \Omega_i \to \mathfrak{M}, \quad\quad X^i \mapsto \mu^i := \int_{\mathcal{H}} \kappa(\cdot, f)\, dX^i(f), \quad \text{for all } i \in [p].
\end{align*}
 {Since every function of $m(X^j)$ is a function of $X^j$, ACI among the embeddings carries over to the distributions:} if
\[
m(X^j) \independent_{\mathcal{A}} m(X^k) \mid m(X^{-(j,k)})
\]
holds with respect to a collection of subspaces \(\mathscr{A}_j \subseteq L^2(P_j \circ m^{-1})\), \(j \in [p]\), where \(L^2(P_j \circ m^{-1})\) denotes the space of real-valued functions on \(\mathfrak{M}\) that are square-integrable under the distribution \(P_j \circ m^{-1}\) of \(m(X^j)\), then
\[
X^j \independent_{\mathcal{A}} X^k \mid X^{-(j,k)}
\]
holds with respect to the transformed function class \(\{\mathscr{A}_j \circ m\}_{j=1}^p\) with \(\mathscr{A}_j \circ m \subseteq L^2(P_j)\). When \( \kappa \) is characteristic, as defined in \citet[Definition 3.2]{muandet2017kernel}, the map \( m \) is injective, so \( \mu^i = m(X^i) \) determines \( X^i \); the composed family $\mathscr{A}_j \circ m$ is then as rich as the corresponding family of functions of $X^j$ itself, and no information about the distributions is lost by working with their embeddings. We therefore build the DASG for $\{X\hi j\}\lo {j=1}\hi p$ by recovering the ACI structure among their kernel mean embeddings $\{m(X^j)\}\lo{j=1}\hi p$.

To this end, we place a second-layer kernel on \(\mathfrak{M}\). Let \(\phi(\mu, \nu)\) be a reproducing kernel on \(\mathfrak{M}\), such as a Gaussian RBF kernel or a polynomial kernel derived from \(\langle \mu, \nu \rangle_{\mathfrak{M}}\), and suppose \(\phi(\mu, \nu) = \Phi(\langle \mu, \nu \rangle_{\mathfrak{M}}, \|\mu\|_{\mathfrak{M}}, \|\nu\|_{\mathfrak{M}})\) for a scalar-valued function \(\Phi: \mathbb{R}^3 \to \mathbb{R}\). On the image of the embedding, the inner product admits the integral representation
\begin{equation}\label{eq:inner_product}
    \langle \mu, \nu \rangle_{\mathfrak{M}} = \iint_{ \mathcal{H}\times\mathcal{H}} \kappa(f, g) \, dX(f) \, dX^{\prime}(g),
\end{equation}
for any \(\mu = m(X)\) and \(\nu = m(X^{\prime})\) with \(X, X^{\prime} \in \Omega_j\). By \eqref{eq:inner_product}, \(\phi\), and hence the induced kernel \(K(X, X^{\prime}) = \phi(m(X), m(X^{\prime}))\), measures similarity directly between distributions through the base kernel \(\kappa\). The following proposition shows that \(K\) is a valid kernel on \(\mathcal{P}(\mathcal{H})\).

\begin{proposition}\label{prop:pdkernel}
Let \(\mathfrak{M}\) be the RKHS defined above and let \(\phi: \mathfrak{M} \times \mathfrak{M} \to \mathbb{R}\) be a positive definite kernel on \(\mathfrak{M}\). Let \(m: \mathcal{P}(\mathcal{H}) \to \mathfrak{M}\) be the kernel mean embedding with respect to a characteristic base kernel \(\kappa\), which is the reproducing kernel of \(\mathfrak{M}\). Define
$K(X, X') := \phi(m(X), m(X'))$ for all \(X, X' \in \mathcal{P}(\mathcal{H})\). Then \(K\) is a positive definite kernel on \(\mathcal{P}(\mathcal{H})\), and it induces a reproducing kernel Hilbert space \(\mathfrak{N}\) of functions on \(\mathcal{P}(\mathcal{H})\).

\end{proposition}

We refer to the triple \((\mathcal{H}, \mathfrak{M}, \mathfrak{N})\) as an \emph{additively nested Hilbert space system}: \(\mathcal{H}\) captures the functional structure of the individual observations, \(\mathfrak{M}\) holds the kernel mean embeddings of the distributions, and \(\mathfrak{N}\) serves as the characteristic family for ACI, encoding the dependence between distributions through their kernel mean embeddings. Within \(\mathfrak{N}\), ACI can be characterized through inner products and projections without operating directly on the non-Euclidean space \(\mathcal{P}(\mathcal{H})\). Moreover, when \(\phi\) is, for example, an RBF kernel on \(\mathfrak{M}\), the kernel \(K\) can be universal or characteristic on compact subsets of \(\mathcal{P}(\mathcal{H})\), so that \(\mathfrak{N}\) is rich enough to distinguish distributions and their dependencies.

\textbf{Mean Additive Precision Operator (MAPO).}
We now define the MAPO to generalize the \textit{Functional Additive Precision Operator} (FAPO) of \citet{li2018nonparametric} and the \textit{Additive Precision Operator} (APO) of \citet{li2014additive}; the term \textit{Mean} emphasizes that the operator is constructed from the kernel mean embeddings introduced above. Let \(K_i\) be the positive definite kernel on \(\Omega_i\) constructed above, which generates the nested Hilbert space \(\mathfrak{N}_i\), and let \(X^i\) denote a random element taking values in the domain of \(K_i\). That is, $K_i(X, X') = \phi(m(X), m(X'))$ for $X, X' \in \Omega_i$, where the second-layer kernel $\phi$ may vary with $i$; for example, a Gaussian $\phi$ may have a component-specific bandwidth $\gamma_i$. The mean element in \(\mathfrak{N}_i\) is \(\mu_{X^i} := \mathbb{E}\{K_i(\cdot, X^i)\}\), which satisfies \(\langle f, \mu_{X^i} \rangle_{\mathfrak{N}_i} = \mathbb{E}\{f(X^i)\}\) for all \(f \in \mathfrak{N}_i\). For this definition to be well posed, we impose the following assumption.

\begin{assumption}\label{ass:kerfinite}
    $\max_{i\in [p]}\{\mathbb{E}[K_i(X^i, X^i)]\} \leq C$, for some \(C>0\) { not depending on $p$}.
\end{assumption}
\noindent For two Hilbert spaces $\mathcal K_1, \mathcal K_2$, let $\mathcal{B}(\mathcal K_1, \mathcal K_2)$ denote the class of all bounded linear operators from $\mathcal K_1$ to $\mathcal K_2$, abbreviated by $\mathcal{B}(\mathcal K_1)$ when $\mathcal K_2 = \mathcal K_1$. Under Assumption~\ref{ass:kerfinite}, the bilinear form $\mathfrak N_i \times \mathfrak N_j \to \mathbb{R}$, $(\phi, \psi) \mapsto \text{cov}[\phi(X \hi i), \psi(X\hi j)]$ is bounded, so by Riesz's representation theorem \citep{conway2019functional} there is a unique covariance operator $\Sigma_{X \hi i X\hi j} \in \mathcal{B}(\mathfrak N_j, \mathfrak N_i)$ such that
\(
\langle \phi, \Sigma_{X \hi i X\hi j} \psi \rangle_{\mathfrak{N}_i} = \text{cov}[\phi(X \hi i), \psi(X \hi j)].
\)
Since $f \in \text{ker}(\Sigma_{X \hi i X \hi i})$ if and only if $\text{var}[f(X \hi i)] = 0$, the null space $\text{ker}(\Sigma_{X \hi i X \hi i})$ contains only functions that are almost surely constant \citep{lee2016additive}. Constants are irrelevant to ACI, so we remove them by resetting $\mathfrak{N}_i$ to $\overline{\mathrm{ran}}(\Sigma_{X \hi i X\hi i})$, or equivalently, by the following assumption.

\begin{assumption}\label{ass:kerspace}
    $\operatorname{ker}(\Sigma_{X \hi i X \hi i}) = \{0\}$ for all $i \in [p]$.
\end{assumption}
\noindent Our construction uses the following notion of a matrix of operators.
\begin{definition}
    An operator $\mathcal A \in \mathcal{B}(\mathfrak{N})$ is called a matrix of operators with respect to $\{\mathfrak{N}_1, \ldots, \mathfrak{N}_p\}$ if there exist $\mathcal A_{ij} \in \mathcal{B}(\mathfrak{N}_j, \mathfrak{N}_i)$ such that, for any $\phi = \phi_1 + \cdots + \phi_p \in \mathfrak{N}$, $\mathcal A\phi = \sum_{i,j=1}^p \mathcal A_{ij} \phi_j$. Here, \(\mathfrak{N} := \mathfrak{N}_1+\cdots+\mathfrak{N}_p\). The collection of all such operators is written as $\times_{i,j=1}^p \mathcal{B}(\mathfrak{N}_j, \mathfrak{N}_i)$.
\end{definition}

\begin{definition}
    The operator $\{\Sigma_{X \hi i X \hi j}\}_{i,j=1}^p$ is called the additive variance operator (AVO), denoted by $\Sigma_{XX}$, if
    \(\Sigma \lo {XX}f = \sum \lo {i=1} \hi p \sum \lo {j=1} ^ p \Sigma \lo {X \hi i X \hi j} f \lo j, \) for all $f = f \lo 1+\cdots+f_p \in \mathfrak N \lo 1+\cdots+\mathfrak N \lo p$,
    where $\Sigma \lo {X \hi i X \hi j}: \mathfrak N \lo {j} \to \mathfrak N \lo {i} $.
\end{definition}
\noindent By \citet{baker1973risk}, for every $\Sigma_{X^i X^j} \in \mathcal{B}(\mathfrak{N}_j, \mathfrak{N}_i)$, there exists a unique operator $\mathbf{C}_{X^i X^j} \in \mathcal{B}(\mathfrak{N}_j, \mathfrak{N}_i)$ with $\|\mathbf{C}_{X^i X^j}\|_{\mathrm{OP}} \leq 1$ such that \(\Sigma_{X^i X^j} = \Sigma_{X^i X^i}^{\frac{1}{2}} \mathbf{C}_{X^i X^j} \Sigma_{X^j X^j}^{\frac{1}{2}}\), and $\mathbf{C}_{X^i X^i}$ is simply the identity mapping in $\mathcal{B}(\mathfrak{N}_i)$.
\begin{definition}\label{def:MAPO}
    The operator $\{\mathbf{C}_{X^i X^j}\}_{i,j=1}^p$ is called the mean additive correlation operator (MACO), and is written as $\mathbf{C}_{XX}$.
    The inverse operator $\mathbf{C}_{XX}^{-1}$ is called the mean additive precision operator (MAPO), and is written as $\mathbf{\Theta}_{XX} = \{\mathbf{\Theta}_{X^i X^j}\}_{i,j=1}^p$.
\end{definition}

\begin{assumption}\label{ass:compact}
    $\mathbf{C} \lo {X \hi iX \hi j}$ is compact for any \((i,j) \in [p]\times[p]\) with $i \not = j$, and $\ker(\mathbf{C}_{XX}) = \{0\}$.
\end{assumption}
\noindent By Assumption~\ref{ass:compact}, $\mathbf{C}_{XX}$ is the sum of the identity and a compact operator with trivial kernel, so its inverse $\mathbf{\Theta}_{XX} := \mathbf{C}_{XX}^{-1} \in \mathcal{B}(\mathfrak N,\mathfrak N)$ is bounded and $\mathbf{C}_{XX}$ is bounded below. As the next theorem shows, a pattern similar to the Gaussian dependence structure reemerges at the operator level, even without assuming Gaussianity.
\begin{theorem}\label{thm1_aci}
    For each $j \in [p]$, let $\mathscr A_j$ be the closure in $L^2(P_j)$ of $\{f - \mathbb{E}f(X^j) : f \in \mathfrak N_j\}$. If Assumptions \ref{ass:kerfinite} to \ref{ass:compact} hold, then for any \((i,j)\in [p]\times[p]\) with \(i \not = j\), ACI with respect to $\{\mathscr A_1, \ldots, \mathscr A_p\}$ satisfies
    \[ X^i \independent_{\mathcal{A}} X^j\mid X^{-(i,j)} \Leftrightarrow \mathbf{\Theta}_{X^iX^j} = 0.\]
\end{theorem}
\noindent Because $\mathbf{C}_{XX}$ is bounded below, the sums $\mathscr A_U + \mathscr A_W$ in Definition~\ref{def:aci} are closed in $L^2(P_X)$, as the proof requires. Theorem~\ref{thm1_aci} identifies the graph at the population level: two distribution-valued nodes are additively conditionally independent given the others exactly when the corresponding block of the MAPO vanishes. We therefore estimate the graph through the MAPO, using the sparsity-inducing procedures of the next section.

\section{Estimation}\label{sec:estimation}
In this section, we present the implementation framework of our proposed methodology. We begin by introducing the coordinate representation of operators in RKHSs and the construction of nested RKHS layers that enable structured estimation. We then describe three sparse estimation strategies for recovering the underlying graph structure. Finally, we provide practical guidelines for tuning kernel and regularization parameters.

\subsection{Coordinate Mapping and Construction of Nested Hilbert Spaces}\label{sec:coordinate}
Let $\mathcal H$ be a finite-dimensional Hilbert space spanned by $\mathfrak B = \{b_1, \ldots, b_m\}$, which need not be linearly independent; for any $h \in \mathcal H$, the vector of coefficients of $h$ with respect to $\mathfrak B$, chosen to have minimum Euclidean norm when $\mathfrak B$ is linearly dependent, is denoted by $[h]_{\mathfrak B}$. For $r = 1, 2$, let $\mathcal H_r$ be spanned by $\mathfrak B_r = \{b_1^{(r)}, \ldots, b_{m_r}^{(r)}\}$. The coordinate of $A \in \mathcal{B}(\mathcal H_1,\mathcal H_2)$ with respect to $\mathfrak B_1$ and $\mathfrak B_2$ is the $m_2 \times m_1$ matrix $_{\mathfrak B_2}[A]_{\mathfrak B_1} = ([Ab_1^{(1)}]_{\mathfrak B_2}, \ldots,[Ab_{m_1}^{(1)}]_{\mathfrak B_2})$, and $_{\mathfrak B_2}[\cdot]_{\mathfrak B_1}$ is called the coordinate mapping. We write $\text{ker}(A)$, $\text{ran}(A)$ and $\overline{\text{ran}}(A)$ for the kernel, the range and the closure of the range of $A$, and $\|A\|_{\mathrm{OP}}$ and $\|A\|_{\mathrm{HS}}$ for its operator norm and Hilbert-Schmidt norm. For a self-adjoint operator $A$ with nonzero eigenvalue-eigenvector pairs $\{(\lambda_i,f_i)\}_{i=1}^r$ and any $c \in \mathbb{R}$, let $A^c = \sum_{i=1}^r \lambda_i^c(f_i\otimes f_i)$, where $f\otimes g$ denotes the rank-one operator $h \mapsto \langle g, h\rangle f$; the Moore-Penrose inverse $A^{\dagger}$ corresponds to $c=-1$, and we write $A^{\dagger c} = (A^{\dagger})^{c}$. The full definitions and the properties of the coordinate mapping used in our computations, which follow immediately from \citet[][Theorem 8]{li2018nonparametric}, are given in the Supplementary Material.

Let $X_1, \ldots, X_n$ be an independent and identically distributed (i.i.d.) sample of $X$. To clarify notation, we use indices such as $i, j, \ldots$ to represent components and $a, b, \ldots$ to represent subjects; for example, $X^i_a$ denotes the $i$-th component of $X_a$. In practice, we do not observe $X_a$ directly; instead, for each subject $a$ we observe $p$ sequences of functions $\{f^i_{a,u}\}_{u=1}^{N_i}$, $i \in [p]$, where each $f_{a,u}^{i}$ is evaluated at a finite set of time points $S_a = \{t_{a1}, \ldots, t_{am_a}\} \subseteq T$. Note that, given \(X^i_a\), \(\{f^i_{a,u}\}_{u=1}^{N_i}\) are \(N_i\) i.i.d. samples from the distribution $X^i_a$. Each $f^i_{a,u}$ is represented in the RKHS generated by a positive definite kernel $\kappa_T$ on $T$, such as the Gaussian kernel $\kappa_T(s,t) = \exp\{-\gamma_T (s-t)^2\}$ used in our numerical studies, through Tikhonov-regularized interpolation: with $K_T^{(a,a)} = \{\kappa_T(s,t)\}_{s,t \in S_a}$, the coefficient vector $c$ of $f^i_{a,u}$ with respect to $\{\kappa_T(\cdot, t) : t \in S_a\}$ minimizes $\|f^i_{a,u}(S_a) - K_T^{(a,a)} c\|^2 + \epsilon_T \lambda_{\max}(K_T^{(a,a)})\, c^\top K_T^{(a,a)} c$, where $\epsilon_T > 0$ is a relative ridge parameter. The inner products in $\mathcal H_i$ are then approximated by Simpson's rule \citep{davis2007methods}. Here $\mathcal H_i$ carries the $L^2(T)$ inner product, and $\kappa_T$ is used only to interpolate the discretely observed curves. This construction accommodates both balanced and unbalanced designs; its details are given in the Supplementary Material.

We now construct the first-layer RKHSs $\{\mathfrak{M}_i\}_{i=1}^p$ using the common reproducing kernel $\kappa$ introduced in Section~\ref{sec:mapo}. The mean embedding \(m_i(X_a^i) = \int_{\mathcal{H}_i} \kappa(\cdot,f) \, dX_a^i(f)\) is estimated by \(m_i(\hat{X}^i_{a})\), where \(\hat{X}^i_{a} := N_i^{-1} \sum_{u=1}^{N_i} \delta_{f_{a,u}^i}\) is the empirical distribution and $\delta_f$ denotes the Dirac measure at $f$. The inner product of the estimated mean embeddings in $\mathfrak{M}_i$ is
\begin{align}\label{eq:inner_product2}
    \langle m_i(\hat{X}^i_{a_k}), m_i(\hat{X}^i_{a_l})\rangle_{\mathfrak{M}_i} = \frac{1}{N_i^2}\sum_{u_k=1}^{N_i}\sum_{u_l=1}^{N_i} \kappa\left(f^i_{a_k,u_k}, f^i_{a_l,u_l}\right).
\end{align}
Lastly, we construct the second-layer kernels $K_i:\Omega_i\times\Omega_i \to \mathbb{R}$, $i \in [p]$, by
\[
K_i(\hat{X}^i_{a_k}, \hat{X}^i_{a_l}) = \Phi\big(\langle m_i(\hat{X}^i_{a_k}), m_i(\hat{X}^i_{a_l})\rangle_{\mathfrak{M}_i}, \|m_i(\hat{X}^i_{a_k})\|_{\mathfrak{M}_i}, \|m_i(\hat{X}^i_{a_l})\|_{\mathfrak{M}_i}\big),
\]
where \(\|m_i(\hat{X}^i_{a_k})\|_{\mathfrak{M}_i} = \langle m_i(\hat{X}^i_{a_k}), m_i(\hat{X}^i_{a_k})\rangle_{\mathfrak{M}_i}\hi{\frac{1}{2}}\). Then \(K_i\) induces a second-layer RKHS \(\mathfrak{N}_i\), spanned by \(\mathfrak{B}_i = \{\phi_a^i := K_i(\cdot, \hat{X}_a^i) - \mathbb{E}_n K_i(\cdot, \hat{X}^i) : a \in [n] \}\), where $\mathbb{E}_n$ denotes the sample average over the subjects $a \in [n]$. Let $Q = \mathbf{I}_n - \mathbf{1}_n \mathbf{1}_n^\top / n$, $\mathbf K_i = \{K_i(\hat{X}^i_{a_k}, \hat{X}^i_{a_l})\}_{a_k,a_l=1}^n \in \mathbb{R}^{n \times n}$ and $\mathbf{G}_i = Q \mathbf K_i Q$. Then $[\phi]_{\mathfrak{B}_i} = Q[\phi]_{\mathfrak{B}_i}$ for any $\phi \in \mathfrak{N}_i$, and the inner product in $\mathfrak{N}_i$ can be expressed as \(\langle \phi, \psi \rangle_{\mathfrak{N}_i} = [\phi]_{\mathfrak{B}_i}^\top \mathbf K_i [\psi]_{\mathfrak{B}_i} = [\phi]_{\mathfrak{B}_i}^\top \mathbf{G}_i [\psi]_{\mathfrak{B}_i}\). We define the sample covariance operator $\hat{\Sigma}_{X^iX^j}$ by
\(
\langle \phi, \hat{\Sigma}_{X^iX^j} \psi \rangle_{\mathfrak{N}_i} = \mathbb{E}_n\left [(\phi(\hat{X}^i\lo a)-\mathbb{E}_n[\phi(\hat{X}^i\lo a)])(\psi(\hat{X}^j\lo a)-\mathbb{E}_n[\psi(\hat{X}^j\lo a)])\right]
\)
for any $(\phi, \psi) \in \mathfrak{N}_i \times \mathfrak{N}_j$, and we define
\[
\mathbf{\hat{C}}_{X \hi i X \hi j} =
\begin{cases}
 \mathbf{I}_{\mathfrak N_i}, & \text{if } i = j, \\
(\hat{\Sigma}_{X \hi i X \hi i} + \epsilon_X \mathbf{I}_{\mathfrak N_i})^{-\frac{1}{2}} \hat{\Sigma}_{X \hi i X\hi j} (\hat{\Sigma}_{X \hi j X \hi j} + \epsilon_X \mathbf{I}_{\mathfrak N_j})^{-\frac{1}{2}}, & \text{if } i \neq j,
\end{cases}
\]
\noindent where $\mathbf{I}_{\mathfrak N_i}$ denotes the identity operator on $\mathfrak N_i$ and \(\epsilon_X\) is a ridge parameter whose selection is discussed in Section~\ref{sec:tuning}. Let \(\mathbf{\hat{C}}_{XX} = [\mathbf{\hat{C}}_{X \hi i X \hi j}]_{i,j \in [p]}\), and define \(\hat{\mathbf{\Theta}}_{XX} = (\mathbf{\hat{C}}_{XX})^\dagger\). Following the coordinate mapping rules, the coordinates of $\hat{\Sigma}_{X^iX^j}$ and $\hat{\mathbf{C}}_{X^iX^j}$ are given below.

\begin{proposition}\label{prop:coordinate}
For any $i, j = 1, \ldots, p$, we have
\(
{}_{\mathfrak{B}_j}[\hat{\Sigma}_{X^jX^i}]_{\mathfrak{B}_i} = n^{-1} \mathbf{G}_i.
\)
For \(i \neq j\), the coordinate of \(\hat{\mathbf{C}}_{X^jX^i}\) is
\(
{}_\mathfrak{B_j}[\hat{\mathbf{C}}_{X^jX^i}]_\mathfrak{B_i} = \big(n^{-1}\mathbf{G}_j + \epsilon_{X}Q\big)^{\dagger \frac{1}{2}} \big(n^{-1}\mathbf{G}_i\big) \big(n^{-1}\mathbf{G}_i + \epsilon_{X}Q\big)^{\dagger \frac{1}{2}},
\)
and for \(i = j\), it is \({}_\mathfrak{B_i}[\hat{\mathbf{C}}_{X^iX^i}]_\mathfrak{B_i} = Q\).
\end{proposition}

\subsection{Sparse Estimation of the Mean Additive Precision Operator}\label{sec:sparse}
In this subsection, we propose three different procedures for the sparse estimation of the Mean Additive Precision Operator (MAPO): Hard Thresholding, MARO, and MGLASSO.

\noindent\textbf{Thresholding via MAPO}: Building upon the sparse precision operator estimation in \citet{li2018nonparametric}, we estimate the edge set by thresholding the Hilbert-Schmidt norms of the off-diagonal blocks of the MAPO:
\[
\hat{\mathrm{E}}(\rho_n, \epsilon_X) = \left\{ (i, j) \in (V \times V) \setminus \Delta : \|\hat{\mathbf{\Theta}}_{X^iX^j}\|_{\mathrm{HS}} \geq \rho_n \right\},
\]
where \( \Delta = \{(i,i): 1 \leq i \leq p\} \) and \( \rho_n \) is a regularization parameter that controls the sparsity level of the estimated graph. Corollary~\ref{cor:rhochoice} gives the rate conditions on \( \rho_n \) that guarantee consistent graph recovery, and the bootstrap rule used to choose it in practice is described in the Supplementary Material. Because direct matrix inversion of \(_\mathfrak{B}[\hat{\mathbf{C}}_{XX}]_\mathfrak{B} \in \mathbb{R}^{np\times np}\), where \( \mathfrak{B} := \bigcup_{i=1}^p \mathfrak{B}_i \), becomes computationally prohibitive when $n$ and $p$ are large, we compute these norms through a closed-form coordinate representation relative to the union basis \( \mathfrak{B}\), which is given in the Supplementary Material.

\noindent\textbf{Neighborhood group lasso selection}: This method is built upon the concept of neighborhood selection in graphical models \citep{meinshausen2006high,Lee2023}. We extend it to the setting of random distributions of functions and propose the Mean Additive Regression Operator (MARO). For $i \in [p]$, let $X^{-i}$ denote the subvector of $X$ obtained by removing $X^i$. Let $\mathfrak N_{-i} := \sum_{j \neq i}\mathfrak N_j$, and let $\mathrm{L}_i:\mathcal{B}(\mathfrak N_i,\mathfrak N_{-i}) \to \mathbb{R}$ be defined as
\[\mathrm{L}_i(B) = -2\langle \hat{\Sigma}_{X^{-i}X^i},B \rangle_{\mathrm{HS}} +\langle B,\hat{\Sigma}_{X^{-i}X^{-i}}B\rangle_{\mathrm{HS}}.\]
As in least squares regression, we minimize \( \mathrm{L}_i(B) \) to find the linear operator \( B \) that best predicts \( X^i \) from \( X^{-i} \). To promote sparsity, we minimize the penalized objective function
\[
\mathrm{PL}_i(B) = \mathrm{L}_i(B) + \lambda_n \|B\|_{\mathrm{HS}}^2 + \lambda_n \left( \sum_{j \in V \setminus \{i\}} \|(B)_j\|_{\mathrm{HS}} \right)^2,
\]
where \((B)_j\) represents the block of the operator \(B\) corresponding to node \(j\); the first penalty controls the overall complexity of \(B\), while the second encourages group sparsity across the blocks. For simplicity, we use the same tuning parameter $\lambda_n$ for both penalties. Let \(\hat{B}_i = \argmin_{B}\{\mathrm{PL}_i(B)\}\) and estimate the neighborhood of node \(i\) by \(\mathrm{\hat{N}}_i = \{j \in V \setminus \{i\} : \|(\hat{B}_i)_j\|_{\mathrm{HS}} \neq 0\}\). The final graph is estimated by either the more inclusive OR criterion or the more conservative AND criterion,
\[
\mathrm{\hat{E}}_{\text{OR}} = \{(i, j) : i \in \mathrm{\hat{N}}_j \text{ or } j \in \mathrm{\hat{N}}_i\}, \quad
\mathrm{\hat{E}}_{\text{AND}} = \{(i, j) : i \in \mathrm{\hat{N}}_j \text{ and } j \in \mathrm{\hat{N}}_i\}.
\]
To enhance computational scalability, we solve this problem in a low-dimensional RKHS spanned by the leading eigenvectors of $\mathbf{G}_i$; the resulting low-dimensional representation of $\mathrm{PL}_i$ is given in the Supplementary Material.

\noindent \textbf{ Mean Graphical LASSO (MGLASSO)}: Inspired by \citet{qiao2019functional} and \citet{solea2022copula}, the Mean Graphical LASSO (MGLASSO) estimator is obtained by solving a group graphical lasso problem in reduced orthonormal coordinates of the mean additive correlation operator. Let $A_i = (n^{-1}\mathbf{G}_i)^{\frac{1}{2}}(n^{-1}\mathbf{G}_i + \epsilon_X Q)^{\dagger\frac{1}{2}}$; it follows from Proposition~\ref{prop:coordinate} that $A_iA_j$ is the coordinate of $\hat{\mathbf{C}}_{X^iX^j}$ with respect to orthonormal bases of $\mathfrak{N}_i$ and $\mathfrak{N}_j$. For $m \leq n-1$, let $U_i \in \mathbb{R}^{n\times m}$ contain the eigenvectors of $\mathbf{G}_i$ associated with its $m$ largest eigenvalues, and let $\bar{\mathbf{C}} \in \mathbb{R}^{mp\times mp}$ be the compressed correlation matrix whose $(i,j)$-th $m \times m$ block is $U_i^\top A_iA_jU_j$ for $i \neq j$ and $\mathbf{I}_m$ for $i = j$. The estimator is
\begin{equation}\label{equ:MFGLASSO}
     {\bar{\mathbf{\Theta}}} = \operatorname*{arg\,max}_{\mathbf{\Theta} \succ 0} \left[ \log \operatorname{det}(\mathbf{\Theta}) - \operatorname{tr}( \bar{\mathbf{C}}\mathbf{\Theta}) - \lambda_n \sum_{i \neq j} \|\mathbf{\Theta}_{[i][j]}\|_{ \mathrm{F}} \right],
\end{equation}
where $\mathbf{\Theta} \succ 0$ means that $\mathbf{\Theta}$ is positive definite, \(\mathbf{\Theta}_{[i][j]}\) is the \((i,j)\)-th \(m\times m\) block of \(\mathbf{\Theta} \in \mathbb{R}^{mp\times mp}\), $\|\cdot\|_{\mathrm{F}}$ is the Frobenius norm, and $\lambda_n \geq 0$ denotes the regularization parameter (the next subsection discusses how to select this parameter). We solve problem \eqref{equ:MFGLASSO} by block coordinate descent. The Supplementary Material gives the computational details. The sparse precision matrix estimate $\bar{\mathbf{\Theta}}$ defines the edge set
\[
\hat{\mathrm{E}} = \left\{ (i,j) \in V^2 \,\big|\, i \neq j, \, {\|\bar{\mathbf{\Theta}}_{[i][j]}\|_{\mathrm{F}}} \neq 0 \right\}.
\]
Because MARO and MGLASSO retain only the leading eigenvectors of each $\mathbf{G}_i$, for a fixed number of retained eigenvectors they estimate the graph of the compressed operators rather than that of the MAPO itself; the two graphs agree more closely as the number of retained eigenvectors increases, whereas Hard Thresholding targets the graph of the MAPO directly.

\subsection{Tuning Parameters}\label{sec:tuning}
The model requires tuning of the kernel parameters in \( \kappa_T \), \( \kappa \) and \( K_1, \ldots, K_p \), as well as the regularization parameters \( \epsilon_T \), \( \epsilon_X \), \( \rho_n \), and \( \lambda_n \). Below, we outline the procedures for selecting these parameters; the explicit forms of all criteria are given in the Supplementary Material.

\noindent \textbf{Tuning the kernel parameters and $\epsilon_T$, $\epsilon_X$:} For Gaussian RBF kernels of the form $\exp(-\gamma d^2)$, we set $1/\sqrt{\gamma}$ to the average of the unsquared pairwise distances $d$ between the points at which the kernel is evaluated: the time points for \( \gamma_T \), the curves for \( \varrho_i \), and the estimated mean embeddings for \( \gamma_i \). This is a variant of the rule of \citet{lee2013general}, who average squared distances. To select the regularization parameters \(\epsilon_T\) and \(\epsilon_X\), we adopt the Generalized Cross-Validation (GCV) approach as a computationally efficient alternative to leave-one-out cross-validation, and minimize the GCV criteria over a grid of values.

\noindent \textbf{Choosing the threshold $\rho_n$:} The selection of an appropriate threshold is crucial to ensure that the estimated graph accurately approximates the true underlying graph structure. It relies on the following smoothness assumption.
\begin{assumption}\label{ass:smoothness}
There exists a bounded operator $\mathbf{D}_{X^iX^j}$ such that $\mathbf{C}_{X^iX^j} = \Sigma_{X^iX^i}^{\frac{1}{2}+\beta}\mathbf{D}_{X^iX^j}\Sigma_{X^jX^j}^{\frac{1}{2}+\beta}$
holds for some $\beta > 0$, with $\beta$ being the smoothness index. Also, we have
\(\max_{i \not = j}\|\mathbf{D}_{X \hi i X \hi j}\|_{\mathrm{HS}} \leq c\) for some constant $c>0$ that does not depend on $p$.

\end{assumption}
\noindent Under this assumption, $\rho_n$ is chosen to dominate the convergence rate $\tau_n$ of the estimated MAPO while remaining below the minimal signal strength, as established in Corollary~\ref{cor:rhochoice}.

\noindent \textbf{Choosing the sparsity parameter $\lambda_n$:}
For MARO and MGLASSO, common approaches for tuning $\lambda_n$ include the Akaike Information Criterion (AIC), Bayesian Information Criterion (BIC) and stability selection \citep{meinshausen2010stability}; for MGLASSO, we recommend using the BIC. When the sample size is small, we suggest a method similar to stability selection, as in \cite{zhang2024copula}: we fit a relatively dense graph, refit the model on $50$ bootstrap samples, and retain the edges that appear in at least $80\%$ of the replicates.

\section{Asymptotic Theory}\label{sec:theory}

\def \frakN {\mathfrak N}
\def \frakM {\mathfrak M}

\def \V {\Sigma}
\def \coij {\V \lo {X \lo i X \lo j}}
\def \hcoij {\hat \V \lo {X \lo i X \lo j}}
\def \dK {\partial K}

\def \calH {\mathcal H}
\def \calB {\mathcal B}
\def \calP {\mathcal P}

\def\tsum{{\textstyle\sum}}
\def\proof{\noindent {\sc Proof. }}
\def\eop{\hfill $\Box$ \\
}

\def\half{^{\mbox{\tiny $\frac{1}{2}$}}}

In this section, we derive the asymptotic properties of the MAPO estimator and the thresholding estimator of its graph as \(p\) diverges. The analysis of MARO and MGLASSO rests on the same uniform bounds for the sample correlation operators, but their selection consistency also requires an analysis of the penalized criteria, which we do not pursue here. Unlike in functional graphical models, the nodes are latent and observed only through finitely many draws, so the second-layer features $K_i(\cdot, X_k^i)$ must themselves be estimated, and their error must be carried through the nonlinear second-layer kernel and controlled uniformly over all subject--node pairs. Our analysis proceeds in four steps: we first establish concentration inequalities for the embedded kernel functions, which control this error; we then derive the uniform convergence of the sample mean elements and covariance operators, followed by that of the sample correlation and precision operators; finally, we derive the convergence rate obtained by balancing the estimation error against the regularization bias and the resulting choice of the threshold for graph recovery. For positive sequences $a_n$ and $b_n$, we write $a_n \prec b_n$ if $a_n/b_n \to 0$ and $a_n \preceq b_n$ if $a_n/b_n$ is bounded, with $\succ$ and $\succeq$ defined analogously; for self-adjoint operators $A$ and $B$, $A \preceq B$ means that $B - A$ is positive semidefinite.
\subsection{Sample Mean Elements and Covariance Operators}\label{sec:sampling}
As in Section 2, $\mathcal{H}_i$ denotes the Hilbert space of functions defined on an interval $T \subseteq \mathbb{R}$. Let $\mathrm{B}(\mathcal{H}_i)$ be the Borel $\sigma$-field generated by all open sets in $\mathcal{H}_i$. Recall that $\Omega_i = \mathcal{P}(\mathcal{H}_i)$ is the collection of Borel probability measures on the measurable space $(\mathcal{H}_i, \mathrm{B}(\mathcal{H}_i))$. Furthermore, let $(\Omega, \mathcal{F}, P)$ be a probability space, and consider the random distribution vector $X = (X^1, \dots, X^p): \Omega \to \Omega_X$, where $\Omega_X = \Omega_1 \times \dots \times \Omega_p$, with distribution $P_X = P \circ X^{-1}$. Our asymptotic framework is based on the following two-layer sampling mechanism:
\begin{enumerate}
    \item[-] First layer: $\{X \lo k = (X \lo k \hi 1, \ldots, X \lo k \hi p)\} \lo {k \in [n]} \subset \Omega \lo X$ are \emph{i.i.d.} draws from the distribution $P \lo X$;
     \item[-] Second layer (given $X \lo k \hi i$): $\{ f \lo {k,\ell} \hi {i}\} \lo {\ell \in [N \lo i]} \subset \calH \lo i$ are \emph{i.i.d.} draws from the distribution $X \lo k \hi i$, for each $(i,k) \in [p] \times [n]$.
\end{enumerate}
Here the subject index $k$ and the draw index $\ell$ play the roles of $a$ and $u$ in Section~\ref{sec:coordinate}. The analysis treats each draw $f^i_{k,\ell}$ as an observed element of $\mathcal H_i$; the interpolation of discretely observed curves in Section~\ref{sec:coordinate} and, for MARO and MGLASSO, the truncation to leading eigenvectors are not covered by it. Next, recall the first-layer RKHS $\mathfrak{M}_i = \overline{\operatorname{span}}\{\kappa(\cdot,f) : f \in \mathcal{H}_i\}$, equipped with the mean embedding $m_i$ defined by the integral:
\(
m_i(X_k^i) = \int_{\mathcal{H}_i} \kappa(\cdot,f) \, dX_k^i(f),
\)
where $\kappa = \kappa_i : \mathcal{H}_i \times \mathcal{H}_i \to \mathbb{R}$ is a positive definite kernel. Since $X_k^i$ is not directly observed, we construct the empirical probability measure ${\hat{X}}_k^i$ for each $(i,k) \in [p] \times [n]$ as
\begin{align}\label{def: x hat}
 {\hat{X}}_k^i(B) = \frac{1}{N_i} \sum_{\ell=1}^{N_i} \delta_{f_{k,\ell}^i}(B),
\end{align}
where $\delta_{f}(\cdot)$ denotes the \emph{Dirac measure} satisfying $\delta_{f}(B) = \mathbb{I}(f \in B)$ for $f \in \mathcal{H}_i$ and $B \in \mathrm{B}(\mathcal{H}_i)$. Using the kernel $K_i$ from Section~\ref{sec:mapo}, we further recall the second-layer RKHS $\mathfrak{N}_i = \overline{\operatorname{span}}\{K_i(\cdot,x) : x \in \Omega_i\}$. The empirical mean element and covariance operator, computed from the empirical measures ${\hat{X}}_k^i$, are then given by
\begin{align}\label{def: sample mean and co}
    \begin{split}
    \hat \mu \lo i = \mathbb{E}_n \{ K \lo i (\cdot, \hat X \hi i \lo k)\}, \quad \hat{\Sigma} \lo {X \hi i X \hi j} = \mathbb{E}_n \{ K \lo i (\cdot, \hat X \hi i \lo k) \otimes K \lo j (\cdot, \hat X \hi j \lo k) \} - \hat \mu \lo i \otimes \hat \mu \lo j,
    \end{split}
\end{align}
for each $(i,j) \in [p] \times [p]$, where $\mathbb{E}_n$ denotes the empirical expectation over $n$ observations.

\subsection{Concentration Bound for Kernel Functions in $ \mathfrak N_i$}
For the theoretical analysis, we take the second-layer kernel $K \lo i:\Omega \lo i\times\Omega \lo i \to \mathbb{R}$ of Section~\ref{sec:mapo} to be the Gaussian kernel of the mean embeddings; that is, for any $i \in [p]$ and $x, x^\prime \in \Omega_i$,
\[K \lo i( x,x^\prime) = \exp (- \gamma_i \| m \lo i( x) - m \lo i( x^\prime) \| \hi 2 \lo {\frakM \lo i }), \] where $\gamma_i > 0$ is the bandwidth of $K_i$, which may differ from that of $\kappa$ in Section~\ref{sec:mapo}.
Since $K_i$ depends on the distributions only through the injective mean embedding $m \lo i:\Omega \lo i \to \mathfrak M\lo i$, it is convenient to define the kernel $K \hi * \lo i: \frakM \lo i \times \frakM \lo i \to \real$ by
\begin{align*}
 K \hi * \lo i(m, m') = \exp (- \gamma_i \| m - m' \| \lo {\frakM \lo i } \hi 2),
\end{align*}
for any $m,m' \in \frakM \lo i$, so that $K_i(x,x') = K^*_i\{m_i(x), m_i(x')\}$ for all $x,x' \in \Omega_i$. Let $\frakN \hi * \lo i = \overline{\operatorname{span}}\{K\lo i \hi *(\cdot,m),m \in \mathfrak M \lo i\}$ be its induced RKHS. Thus $K^*_i$ is the Gaussian choice of the second-layer kernel $\phi$ in Section~\ref{sec:mapo} for node $i$. Note that the feature map $m \mapsto K \hi * \lo i(\cdot, m)$ is a mapping from $\frakM \lo i$ to $\frakN \hi * \lo i$. Let $\dK \lo i \hi*(m)\in \mathcal B(\frakM \lo i,\frakN \hi * \lo i)$ denote the Fréchet derivative of this feature map at any $m \in \frakM \lo i$. To ensure the existence of the Fréchet derivative, we require the following assumption on the kernel $K^*_i$.
\begin{assumption}\label{ass:contdiff2}
    The kernel \( K^*_i(\cdot, \cdot) \) is continuously differentiable for all \( i \in [p]\).
\end{assumption}
\noindent Since our $K \lo i \hi *$ is a Gaussian kernel, this assumption holds. The next proposition establishes the interchangeability between the Fréchet derivative and the inner product of the RKHS.
\begin{proposition}\label{prop:Frechetderivative}
    Suppose Assumption \ref{ass:contdiff2} holds. Then for any $m, m', h \in \mathfrak M \lo i$, the Fréchet derivative $\dK \lo i \hi*(m)$ satisfies $\langle \dK \lo i \hi*(m)\, h,\, K \hi * \lo i(\cdot, m') \rangle_{\frakN \hi * \lo i} = \partial_1 K \hi * \lo i (m,m')\, h$, where $\partial_1 K \hi * \lo i (m,m')$ denotes the Fréchet derivative of $K \hi * \lo i(\cdot, m')$ at $m$.
\end{proposition}
\noindent Using Proposition \ref{prop:Frechetderivative}, we establish a \emph{uniform bound} for the operator norm of $\dK_i^*$. This result is formalized in the following lemma.
\begin{lemma}[Uniform bound on $\dK_i^*$]\label{lm: uniform bound of the derivative}
     {If $\max_{i \in [p]}\gamma_i \leq \bar\gamma$ for some constant $\bar\gamma > 0$, then} there exists a constant $C_K > 0$ such that
    \(
    \sup \left\{ \|\dK_i^*(m)\|_{\mathrm{OP}} : m \in \mathfrak{M}_i \right\} \leq C_K.
    \)
\end{lemma}
\noindent This lemma guarantees that the operator norm of $\dK_i^*$ is uniformly bounded across the entire space $\mathfrak{M}_i$, which implies the Lipschitz continuity of the feature map \( x \mapsto K_i(\cdot, x) \) from \( \mathcal{P}(\mathcal{H}_i) \) to \( \mathfrak{N}_i \) with respect to the distance between mean embeddings. We impose the bandwidth condition of Lemma~\ref{lm: uniform bound of the derivative} throughout the remainder of the paper. Let \( m_i \) denote the mean embedding for the \( i \)-th node as defined above.
\begin{lemma}[Lipschitz continuity of \( K_i \)]\label{lm: lipschitz continuity}
    Under Assumption \ref{ass:contdiff2}, for any \( i \in [p] \) and \( x, x' \in \mathcal{P}(\mathcal{H}_i) \), we have
    \(
    \| K_i(\cdot, x) - K_i(\cdot, x') \|_{\mathfrak{N}_i} \leq C_K \| m_i(x) - m_i(x') \|_{\mathfrak{M}_i},
   \)
    where \( C_K \) is the constant defined in Lemma \ref{lm: uniform bound of the derivative}.
\end{lemma}
\noindent Next, we derive a \emph{stochastic} concentration inequality in Hilbert spaces, which holds conditionally on the latent distribution and will be used to control the error from approximating each $X_k^i$ by its $N_i$ samples.
Let \( \mathbb E \lo {N}(m) = \frac{1}{N} \sum_{\ell \in [N]} {m}^\ell \) denote the sample mean operator, where \(\{{m}^\ell\}_{\ell \in [N]}\) is an arbitrary set of elements in a generic Hilbert space. For any \( a, b \in \mathbb{R} \), define \( a \wedge b = \min(a, b) \).

\begin{theorem}[Stochastic concentration inequality in Hilbert spaces]\label{thm: Stochastic concentration inequality in Hilbert spaces}
If (i) $(m,X)$ is an $\frakM \times \calP(\calH)$-valued random element with distribution $P \lo {m,X}$, where $\frakM$ and $\calH$ are two Hilbert spaces, and (ii) $\{m \hi \ell\} \lo {\ell \in [N]} $ are independent samples from the conditional distribution $m \mid X$ with $\mathbb E(m \hi \ell \mid X) =0$ and $\|m \hi \ell \| \lo \frakM \leq C \lo 0$ $P \lo {m,X}$-almost surely for all $\ell \in [N]$, where $\|\cdot\| \lo \frakM$ is the norm of $\frakM$ and $C \lo 0 >0$ is a constant, then, for every $t>0$, the following inequality holds $P \lo {m,X}$-almost surely:
$$P\left( \| \mathbb E \lo {N} (m) \| \lo \frakM \geq t \mid X \right) \leq 2 \exp \left\{- N \{2C \lo 0 (1 + C \lo 0)\} \inv (t \wedge t \hi 2) \right\}.$$
\end{theorem}

For any \((i, k) \in [p] \times [n]\), let \( m_i({\hat{X}}_k^i) \) denote the mean embedding of the empirical probability measure \({\hat{X}}_k^i\). We now derive a concentration inequality for \( m_i({\hat{X}}_k^i) \). To establish this result, we impose the following boundedness condition on the first-layer kernel \(\kappa_i\):

\begin{assumption}\label{ass: bounded kappa}
    The kernel \(\kappa_i\) satisfies \(|\kappa_i(f, f')| \leq 1 \) for all \( f, f' \in \mathcal{H}_i \) and \( i \in [p] \).
\end{assumption}
\noindent The following theorem establishes a \emph{concentration inequality for empirical kernel mean embeddings} in RKHSs. This result characterizes the deviation between the finite-sample empirical mean embedding \( m_i({\hat{X}}_k^i) \) and its population counterpart \( m_i(X_k^i) \), providing an exponential tail bound under the bounded kernel assumption.
\begin{theorem}[Concentration Inequality for Empirical Mean Embeddings]\label{thm: CI for X hat}
If Assumption \ref{ass: bounded kappa} is satisfied, then given any $t > 0$, for all $(i,k) \in [p] \times [n]$, we have
\begin{align*}
 P \left( \| m \lo i (\hat X \hi i \lo k) - m \lo i (X \hi i \lo k) \| \lo {\frakM \lo i} \geq t \right) \leq 2 \exp \left\{ - N \lo i (t \wedge t \hi 2) / 12\right\}.
\end{align*}
\end{theorem}
\noindent Then we establish a \emph{uniform concentration inequality for nested kernel mappings} of empirical probability measures, extending Theorem \ref{thm: CI for X hat} to the second-layer kernel by using \( K_i(\cdot, {\hat{X}}_k^i) \), leveraging the Lipschitz continuity from Lemma \ref{lm: lipschitz continuity} and a union bound over all \((i,k)\) pairs.

\begin{coro}[Uniform Concentration for Nested Kernel Mappings]\label{cor: UCI for nested kernel}
Under Assumptions \ref{ass:contdiff2} and \ref{ass: bounded kappa}, we have, for any $0 < t \leq C_K$,
\begin{align*}
P \left( \max \lo {(i,k) \in [p] \times [n]} \| K \lo i (\cdot, \hat X \hi i \lo k ) - K \lo i (\cdot, X \hi i \lo k ) \| \lo {\frakN \lo i} \geq t \right) \leq 2 \exp \left\{- N \lo \min (t \wedge t \hi 2) / ( 12 C \hi 2 \lo K) + \log (n p)\right\},
\end{align*}
where $N \lo \min = \min \{N \lo i: i \in [p]\} $ and $C \lo K$ is defined in Lemma \ref{lm: uniform bound of the derivative}. Moreover, if $\log(np)/N_{\min} \to 0$, then we have \(\max \lo {(i,k) \in [p] \times [n]} \| K \lo i (\cdot, \hat X \hi i \lo k ) - K \lo i (\cdot, X \hi i \lo k ) \| \lo {\frakN \lo i} = O_p\left( \sqrt{\frac{\log(np)}{N_{\text{min}}}} \right).\)
\end{coro}
{Theorem \ref{thm: CI for X hat} and Corollary \ref{cor: UCI for nested kernel} highlight a fundamental difference between our framework and traditional functional graphical models: we cannot directly access each \(X_k^i\), since each \(X_k^i\) is a distribution rather than a single function. Instead, we only observe finitely many sample draws from each distribution, so that the kernel functions \(K_i(\cdot, X_k^i)\) themselves must be estimated. We estimate them through the kernel mean embeddings of the empirical measures; Lemma~\ref{lm: lipschitz continuity} carries the error of these embeddings through the nonlinear second-layer kernel with a constant that does not depend on the distributions, and Corollary \ref{cor: UCI for nested kernel} shows that the resulting error is uniformly of order \(\sqrt{\log(np)/N_{\min}}\).}

{This additional layer of estimation error distinguishes our theory from that of existing functional graphical models: as shown below, it enters the convergence rates of all subsequent estimators through the term \(\sqrt{\log(np)/N_{\min}}\), in addition to the term \(\sqrt{\log p/n}\) arising from the finite number of subjects.}

\subsection{Consistency of Mean Elements and Covariance Operators}
Next, we show the consistency of the sample mean (\(\hat{\mu}_i\)) and covariance operators (\(\hat{\Sigma}_{X \hi i X \hi j}\)). To separate the two sources of error, we define the intermediate mean and covariance operators, $\tilde \mu \lo i = \mathbb E \lo n\{ K \lo i (\cdot, X \hi i \lo k)\}$ and $\tilde{\Sigma} \lo {X \hi i X \hi j} = \mathbb E \lo n \{ K \lo i (\cdot, X \hi i \lo k) \otimes K \lo j (\cdot, X \hi j \lo k) \} - \tilde \mu \lo i \otimes \tilde \mu \lo j$ for each $(i,j) \in [p] \times [p]$, which are computed from the unobserved distributions $X_k^i$ rather than their empirical counterparts. The discrepancy between the sample and the intermediate operators is due to the within-subject sampling and is quantified in the following lemma.
\begin{lemma}[Consistency of Intermediate Mean Elements and Covariance Operators]\label{lem:consistofintermediate}
\noindent Suppose that Assumptions \ref{ass:contdiff2} and \ref{ass: bounded kappa} hold and that $\log(np)/N_{\min} \to 0$. Then (1) $\max_{i \in [p]} \| \hat{\mu}_{i} - \tilde{\mu}_{i} \|_{\mathfrak{N}_i} = O_p\left( \sqrt{\frac{\log(np)}{N_{\text{min}}}} \right)$, and (2) $\max_{(i,j) \in [p] \times [p]} \| \hat{\Sigma}_{X \hi i X\hi j} - \tilde{\Sigma}_{X \hi i X\hi j} \|_{\mathrm{HS}} = O_p\left( \sqrt{\frac{\log(np)}{N_{\text{min}}}} \right)$.
\end{lemma}
\noindent The discrepancy between the intermediate and the population operators, on the other hand, is due to the finite number of subjects. Combining the two bounds, we establish the consistency of the sample covariance operator \(\hat{\Sigma}_{X \hi i X\hi j}\) with respect to the true covariance operator \(\Sigma_{X \hi i X\hi j}\) in the following theorem, whose rate consists of a within-subject term and a between-subject term arising from the hierarchical sampling structure.
\begin{theorem}[Consistency of Empirical Covariance Operators]\label{thm:consistencyofsample}
\noindent Suppose that Assumptions \ref{ass:contdiff2} and \ref{ass: bounded kappa} hold and that $\log p/n \to 0$ and $\log(np)/N_{\min} \to 0$. Then
\[
\max_{(i,j) \in [p] \times [p]} \| \hat{\Sigma}_{X \hi i X\hi j} - \Sigma_{X \hi i X\hi j} \|_{\mathrm{HS}} = O_p\left( \sqrt{\frac{\log(np)}{N_{\text{min}}}} \right) + O_p\left( \sqrt{\frac{ \log p}{n}} \right).
\]
\end{theorem}
\subsection{Uniform Convergence of Correlation and Precision Operators}
\noindent To establish the consistency of the sample correlation and precision operators, we require the following additional assumption, which ensures that $\mathbf{C}_{XX}$ is well conditioned.
\begin{assumption}\label{ass:pd}
        There exist two constants $c_{\min}$ and $c_{\max} $ with $0 < c_{\min} \leq c_{\max} < \infty$, not depending on $p$, such that $c_{\min} {\mathbf{I}_{\mathfrak N}} \preceq \mathbf{C}_{XX} \preceq c_{\max} {\mathbf{I}_{\mathfrak N}}.$ Here, $\mathbf{I}_{\mathfrak N}$ is the identity operator on $\mathfrak N$.
\end{assumption}
\noindent The next lemma shows that, under appropriate asymptotic conditions, the Hilbert-Schmidt norms of the sample covariance operators \(\hat{\Sigma}_{X \hi i X \hi i}\) remain stochastically bounded uniformly.
\begin{lemma}[Uniform Boundedness of Empirical Covariance Operators]\label{lem:boundinp}
\noindent For the Gaussian kernels $K_i$ of this section, we have
\(
\max_{i \in [p]} \|\hat{\Sigma}_{X \hi i X \hi i}\|_{\mathrm{HS}} = O_p(1).
\)
\end{lemma}
\noindent Since $\hat{\mathbf{C}}_{X^iX^j}$ involves the ridge parameter $\epsilon_X$, we introduce another intermediate correlation operator, which replaces the sample covariance operators in $\hat{\mathbf{C}}_{X^iX^j}$ by their population counterparts while retaining the ridge parameter: for any \( (i,j) \in [p] \times [p]\),
\[
\mathbf{\tilde{C}}_{X \hi i X \hi j} =
\begin{cases}
 \mathbf{I}_{\mathfrak N_i}, & \text{if } i = j, \\
(\Sigma_{X \hi i X \hi i} + \epsilon_X \mathbf{I}_{\mathfrak N_i})^{-\frac{1}{2}} \Sigma_{X \hi i X\hi j} (\Sigma_{X \hi j X \hi j} + \epsilon_X \mathbf{I}_{\mathfrak N_j})^{-\frac{1}{2}}, & \text{if } i \neq j.
\end{cases}
\]
The following lemma bounds the estimation error: the deviation of the empirical correlation operators \(\hat{\mathbf{C}}_{X \hi i X \hi j}\) from their intermediate counterparts \(\tilde{\mathbf{C}}_{X \hi i X \hi j}\), uniformly over $i \neq j$.
\begin{lemma}\label{lem:consistcorrelationsample}
    If Assumptions \ref{ass:smoothness}, \ref{ass:contdiff2} and \ref{ass: bounded kappa} are satisfied, $\frac{\log p}{n} \to 0$, $\frac{\log(np)}{N_{\min}} \to 0$, $\epsilon_X \to 0$ and $\delta\epsilon_X\hi{-1} \to 0$, then
    \(\max_{i \not = j}\|\hat{\mathbf{C}}_{X \hi i X \hi j} - \tilde{\mathbf{C}}_{X \hi i X \hi j}\|\lo {\mathrm{HS}} = O_p(\delta\epsilon_X\hi{-1}+\delta^2\epsilon_X\hi{-5/2}),\)
    where $\delta = (\frac{\log p}{n})\hi{\frac{1}{2}}+(\frac{\log(np)}{N\lo{\min}})\hi {\frac{1}{2}}$.
\end{lemma}
\noindent Lemma \ref{lem:consistcorrelationsample} quantifies the estimation error. We next bound the regularization bias, that is, the deviation of the intermediate correlation operators from their population counterparts, which is controlled by the smoothness index $\beta$ in Assumption \ref{ass:smoothness}.
\begin{lemma}[]\label{lem:consistcorrelationinter}
    Under Assumption \ref{ass:smoothness} { and $\epsilon_X \to 0$},
    \(\max_{i \not = j}\|\tilde{\mathbf{C}}_{X \hi i X \hi j} - \mathbf{C}\lo{X \hi i X \hi j}\|\lo {\mathrm{HS}} = O(\epsilon_X\hi{1\wedge(\beta+1/2)}).\)
\end{lemma}
\noindent Combining Lemmas \ref{lem:consistcorrelationsample} and \ref{lem:consistcorrelationinter} through the triangle inequality yields the uniform consistency of the empirical correlation operators, where the rate $\eta$ below combines the estimation error and the regularization bias.
\begin{theorem}[Uniform Consistency of the Empirical Correlation Operators]\label{thm:Consistencyofcorr}
    If Assumptions \ref{ass:kerspace}, \ref{ass:smoothness}, \ref{ass:contdiff2} and \ref{ass: bounded kappa} are satisfied, $\frac{\log p}{n} \to 0$, $\frac{\log(np)}{N_{\min}} \to 0$, $\epsilon_X \to 0$ and $\delta\epsilon_X\hi{-1} \to 0$, then
    \[\max_{i \not = j}\|\hat{\mathbf{C}}\lo{X \hi i X \hi j} - \mathbf{C}\lo{X \hi i X \hi j}\|_{\mathrm{HS}} = O_p(\eta),\]
    where $\eta = \delta \epsilon \lo X \hi {-1}+\delta \hi 2 \epsilon \lo X \hi {-5/2}+\epsilon_X \hi { 1 \wedge (\beta+1/2)}$.
\end{theorem}
\noindent Theorem \ref{thm:Consistencyofcorr} gives the uniform convergence rate for the pairwise sample correlation operators. Aggregating over all $p(p-1)$ pairs, we next derive the convergence rate for the joint sample correlation operator \(\hat{\mathbf{C}}_{XX}\) and, under Assumption \ref{ass:pd}, for the MAPO estimator \(\hat{\mathbf{\Theta}}_{XX}\).
\begin{coro}[Consistency of the Correlation and Precision Estimators]\label{cor:consistencyofTheta}
     {Suppose that the conditions of Theorem \ref{thm:Consistencyofcorr} and Assumption \ref{ass:pd} hold. Then}
    \[ \|\hat{\mathbf{C}}\lo{XX} - \mathbf{C} \lo {XX}\|_{\mathrm{HS}} = O_p(p\eta).\]
    Moreover, if $p\eta \prec 1$, then
    \[ \|\hat{\mathbf{\Theta}}\lo{XX} - \mathbf{\Theta} \lo {XX}\|_{\mathrm{HS}} = O_p(p\eta).\]
\end{coro}
\subsection{Choice of the Regularization Parameter}
In this subsection, we suppose that \( N_{\min} \), \( p \), and \( \epsilon_X \) grow or decay polynomially in the sample size \( n \). We choose \( \epsilon_X \) to balance the terms in the bound $p\eta$ of Corollary~\ref{cor:consistencyofTheta} and derive the resulting convergence rate of \( \hat{\mathbf{\Theta}}_{XX} \). Before presenting the main result, we introduce an elementary lemma that compares polynomial and logarithmic rates.

\begin{lemma}\label{lem:quickconverge}
$1 \succ n \hi {-c} \succ (\log n) \hi {a}n \hi {-b} \succ n \hi {-b} $, for any $a,b,c > 0$ with $b > c$.
\end{lemma}

\begin{theorem}[Convergence Rate under Balanced Regularization]\label{thm:optimalrate}
    Suppose the conditions in Corollary \ref{cor:consistencyofTheta} hold. Additionally, let
\(
N_{\min} \propto n^{\pi_N}, \ p \propto n^{\pi_p}, \ \text{and} \ \epsilon_X \propto n^{-\pi_\epsilon},
\)
where \(\propto\) denotes proportionality, \(\pi_N, \pi_p, \pi_\epsilon > 0\) and \(0 < \beta \leq 1\), and suppose that
\[
\pi_p < \frac{(2\beta+1)\pi_N^*}{2(2\beta+3)} \ \text{ if } 0 < \beta \leq \frac{1}{2}, \qquad \pi_p < \frac{\pi_N^*}{4} \ \text{ if } \frac{1}{2} < \beta \leq 1,
\]
where \(\pi_N^* = \pi_N \wedge 1\). Balancing the terms of $\eta$ gives the choice $\epsilon_X \propto n^{-\frac{\pi_N^*}{2\beta+3}}$ if $0 < \beta \leq \frac{1}{2}$ and $\epsilon_X \propto n^{-\frac{\pi_N^*}{4}}$ if $\frac{1}{2} < \beta \leq 1$. These choices yield $p\eta \prec 1$ and the following convergence rate:
\[
\|\hat{\mathbf{\Theta}}_{XX} - \mathbf{\Theta}_{XX}\|_{\mathrm{HS}} =
\begin{cases}
O_p\left[(\log n)^{\frac{1}{2}} n^{-\frac{(2\beta+1) \pi_{N}^{*}}{2(2\beta+3)} + \pi_{p}}\right], & \text{if } 0 < \beta \leq \frac{1}{2}, \\
O_p \left[(\log n)^{\frac{1}{2}} n^{-\frac{\pi_{N}^{*}}{4} + \pi_{p}}\right], & \text{if } \frac{1}{2} < \beta \leq 1,
\end{cases}
\]
where $\eta = \delta \epsilon \lo X \hi {-1}+\delta \hi 2 \epsilon \lo X \hi {-5/2}+\epsilon_X \hi {1 \wedge (\beta+1/2)}$ and $\delta = (\frac{\log p}{n})\hi{\frac{1}{2}}+(\frac{\log(np)}{N\lo{\min}})\hi {\frac{1}{2}}$.
\end{theorem}
\noindent The rate depends on the within-region sample size only through $\pi_N^* = \pi_N \wedge 1$: once $N_{\min}$ grows at least as fast as $n$, the error from observing each distribution through finitely many draws does not change the rate, which then coincides with the rate that the same argument gives when the distributions themselves are observed.
\noindent Denote the convergence rate in Theorem \ref{thm:optimalrate} by \(\tau_n\). The next corollary shows that thresholding at any level \(\rho_n\) between \(\tau_n\) and the minimal signal strength recovers the true graph with probability tending to one.
\begin{coro}\label{cor:rhochoice}
Under the conditions of Theorem \ref{thm:optimalrate}, including the growth condition on $\pi_p$, and with $\epsilon_X$ chosen as in Theorem \ref{thm:optimalrate}, suppose the minimal signal $\theta_{\min} := \min_{(i,j)\in \mathrm{E}}\|\mathbf{\Theta}_{X^iX^j}\|_{\mathrm{HS}}$ satisfies $\tau_n = o(\theta_{\min})$. Then for any threshold $\rho_n$ with $\tau_n \prec \rho_n \prec \theta_{\min}$, we have $ P(\hat{\mathrm{E}}(\rho_n,\epsilon_{X}) = \mathrm{E}) \rightarrow 1$, where $\tau_n$ is
\[
\tau_n =
\begin{cases}
 {(\log n)^{\frac{1}{2}} n^{-\frac{(2\beta+1) \pi_{N}^{*}}{2(2\beta+3)} + \pi_{p}}}, & \text{if } {0 < \beta \leq \frac{1}{2}}, \\
  (\log n)^{\frac{1}{2}} n^{-\frac{\pi_{N}^{*}}{4} + \pi_{p}}, & \text{if } {\frac{1}{2} < \beta \leq 1} {,}
\end{cases}
\]
 {with} \(N_{\min} \propto n^{\pi_N}\), \( p \propto n^{\pi_p}\) and \(\pi_N^* = \pi_N \wedge 1\).
\end{coro}

\section{Simulation}\label{sec:simulation}
In this section we conduct simulation studies to evaluate the proposed methods---Hard Thresholding, MARO, and MGLASSO---described in Section~\ref{sec:sparse}. We compare them against three existing approaches: the Functional Additive Precision Operator (FAPO) of \citet{li2018nonparametric}, the Functional Graphical Lasso (FGLASSO) of \citet{qiao2019functional}, and the Functional Additive Regression Operator (FARO) of \citet{Lee2023}.

To generate distribution-valued nodes, we simulate, for each subject $a \in [n]$ and node $i \in [p]$, $N$ curves
\(
f^i_{a,\ell}(t) = \sum_{k=1}^{5} \big(\zeta^i_{ak} + \xi^i_{a\ell k}\big)\, v_k(t)
\)
for $\ell \in [N],$ observed at $21$ equally spaced time points on $[0,1]$, where $\{v_k\}_{k=1}^{5}$ are the first five Fourier basis functions on $[0,1]$, namely $1$, $\sqrt{2}\sin(2\pi t)$, $\sqrt{2}\cos(2\pi t)$, $\sqrt{2}\sin(4\pi t)$, and $\sqrt{2}\cos(4\pi t)$. The coefficient vectors $\xi^i_{a\ell} = (\xi^i_{a\ell k})_{k=1}^5$ are drawn independently over $\ell$ from $N(0, \sigma_{ai}^2 \mathbf{I}_5)$, and $\zeta^i_a = (\zeta^i_{ak})_{k=1}^5 \sim N(0, \mathbf{I}_5)$, shared by the $N$ curves, determines the mean function of region $i$ for subject $a$; the vectors $\zeta^i_a$ are independent over $a$ and $i$ and independent of all other variables. In contrast to the simulations of \citet{li2018nonparametric}, our simulations encode the dependence through the region-specific \emph{variances} rather than the means: we set $\sigma_{ai}^2 = u_{ai}^2$, where the vectors $(u_{a1}, \dots, u_{ap})^\top$ are drawn independently over $a$ from $N(0, \mathbf{\Theta}_p^{-1})$. The mean functions are thus independent of the graph, and the dependence among the distribution-valued nodes is transmitted only through the variances $(u_{a1}^2, \dots, u_{ap}^2)$. We define the true edge set $\mathrm{E}$ as the set of pairs $(i,j)$ with $i \neq j$ and $\mathbf{\Theta}_{ij} \neq 0$. Since the distribution of node $i$ is determined by $(u_{ai}^2, \zeta^i_a)$, the conditional independence graph of the nodes is that of $(|u_{a1}|, \dots, |u_{ap}|)$. Because the graph $\mathrm{E}$ contains no cycles in any of the four models below, summing the Gaussian density of $(u_{a1}, \dots, u_{ap})$ over the signs of its coordinates leaves a product of hyperbolic cosine factors, one for each edge, so that the density of $(|u_{a1}|, \dots, |u_{ap}|)$ factorizes over $\mathrm{E}$ and $\mathrm{E}$ is exactly the conditional independence graph of the nodes. This design is deliberately unfavorable to methods that summarize each region by its mean curve, because the subject-level mean of each region is independent of the graph, whereas our kernel-embedding construction retains the variance and higher-order features that encode the dependence. Since the dependence is carried here by the variances, a method built on a suitable second-moment summary of each region could also detect it; the advantage of the distributional approach is that it does not require knowing in advance which feature of the within-region distributions carries the dependence.

We evaluate the proposed methods under four distinct dependence structures, each defined by a different precision matrix $\mathbf{\Theta}_p$: Model 1 is a chain model, in which each node is conditionally dependent only on its immediate neighbors, with $\mathbf{\Theta}_{ii} = 1$ and $\mathbf{\Theta}_{ij} = 0.5$ for $|i-j| = 1$; Model 2 is a random block sparse model, in which the first half of the nodes is more densely connected ($5\%$) than the second half ($2\%$), the two halves are not connected to each other, and the graph is redrawn until it contains no cycle; Model 3 is a two-hub model, in which each half of the nodes contains one hub, joined to each other node of its half with probability $0.3$ through an edge whose weight varies in magnitude and sign; and Model 4 is a single-hub sparse model, in which one hub node is connected to each of the remaining nodes with probability $0.3$ and no edge joins two non-hub nodes. The precise constructions of the four precision matrices, including the edge weights and the diagonal adjustments that ensure positive definiteness, are given in the Supplementary Material.

For every model, the proposed methods use a Gaussian kernel for both the mean-embedding kernel $\kappa$ and the kernel $K$ defined over the embedded distributions, with the bandwidths set by the average pairwise distance and $\epsilon_T$ and $\epsilon_X$ selected by generalized cross-validation as described in Section~\ref{sec:tuning}; MARO and MGLASSO use the $5$ leading eigenvectors of each $\mathbf{G}_i$. The three competitors are applied to the mean curves $\bar f^i_a = N^{-1}\sum_{\ell=1}^N f^i_{a,\ell}$ of the regions: FAPO and FARO use a Gaussian kernel on these curves, with the same bandwidth rule and the same selection of the ridge parameter, and FARO uses the same reduced dimension as MARO; FGLASSO uses the first three functional principal component scores of each region. To assess recovery of the graph, we compute the true positive rate (TPR) and false positive rate (FPR) of the estimated graph $\hat{\mathrm{E}}$ relative to the true graph $\mathrm{E}$; their explicit forms are given in the Supplementary Material. For Hard Thresholding and FAPO we employ a thresholding rule with parameter $\rho$, declaring $(i,j)$ an edge when the Hilbert--Schmidt norm of the $(i,j)$-th block of the estimated precision operator is at least $\rho$, and let $\rho$ run over all the observed block norms; for the neighborhood-selection and lasso-based methods we vary the regularization parameter $\lambda$ over $25$ values equally spaced on the logarithmic scale, from $10s$ to $10^{-4}s$ for MARO and FARO, where $s$ is the largest Frobenius norm of the reduced cross-covariance blocks between two nodes, and from $\ell_{\max}$ to $10^{-3}\ell_{\max}$ for MGLASSO and FGLASSO, where $\ell_{\max}$ is the largest Frobenius norm of the off-diagonal blocks of the input correlation matrix. For each method, we obtain the receiver operating characteristic (ROC) curve from the resulting values of TPR and FPR, adding the endpoints $(0,0)$ and $(1,1)$. Applying the OR and AND criteria to MARO gives MARO-OR and MARO-AND, respectively, and applying them to FARO gives FARO-OR and FARO-AND.

We take $n = 50$ or $n = 100$ subjects and fix the number of within-region replicates at $N = N_1 = \cdots = N_p = 100$, mirroring the rsfMRI application in which each ROI is observed through many voxel-level signals. Table~\ref{tab:auc_summary} reports the mean area under the ROC curve (AUC) and its standard error over $50$ replications for $p = 50$; results for $N = 25$ and $N = 50$, and the corresponding average ROC curves, are given in the Supplementary Material. In every model, the best of the three proposed methods attains an AUC of at least $0.95$, and its accuracy increases further with $n$, whereas the competitors remain close to chance. This is expected, since the subject-level means are independent of the graph, so the mean curves carry information about it only through their sampling error. Among the proposed methods, Hard Thresholding performs best in Models 1 and 2, and MGLASSO in the hub models 3 and 4.

\begin{table}[htbp]
\centering
\caption{ AUC values (standard errors in parentheses) under the four models for $p = 50$, $N = 100$ and $n = 50, 100$, averaged over $50$ replications.}
\label{tab:auc_summary}
\begin{adjustbox}{max width=\textwidth}
\begin{tabular}{cccccccccc}
\toprule
$(n, N, p)$ & Model & Hard Thresholding & MGLASSO & MARO-AND & MARO-OR & FAPO & FGLASSO & FARO-AND & FARO-OR \\
\midrule
\multirow{4}{*}{(50, 100, 50)}
& 1 & 0.993 (0.000) & 0.954 (0.001) & 0.972 (0.001) & 0.934 (0.001) & 0.512 (0.005) & 0.513 (0.007) & 0.498 (0.005) & 0.498 (0.006) \\
& 2 & 0.972 (0.004) & 0.905 (0.012) & 0.892 (0.009) & 0.854 (0.009) & 0.510 (0.011) & 0.503 (0.009) & 0.502 (0.011) & 0.504 (0.011) \\
& 3 & 0.954 (0.006) & 0.976 (0.003) & 0.862 (0.007) & 0.840 (0.001) & 0.497 (0.011) & 0.496 (0.011) & 0.498 (0.011) & 0.501 (0.012) \\
& 4 & 0.868 (0.013) & 0.953 (0.007) & 0.764 (0.011) & 0.828 (0.004) & 0.506 (0.009) & 0.521 (0.009) & 0.515 (0.010) & 0.512 (0.010) \\
\midrule
\multirow{4}{*}{(100, 100, 50)}
& 1 & 0.997 (0.000) & 0.967 (0.001) & 0.977 (0.000) & 0.951 (0.001) & 0.525 (0.005) & 0.522 (0.006) & 0.502 (0.006) & 0.500 (0.006) \\
& 2 & 0.989 (0.002) & 0.950 (0.008) & 0.940 (0.005) & 0.898 (0.006) & 0.504 (0.011) & 0.500 (0.011) & 0.499 (0.012) & 0.499 (0.012) \\
& 3 & 0.990 (0.002) & 0.997 (0.001) & 0.899 (0.005) & 0.849 (0.001) & 0.495 (0.009) & 0.518 (0.011) & 0.499 (0.010) & 0.502 (0.010) \\
& 4 & 0.978 (0.007) & 0.993 (0.002) & 0.805 (0.010) & 0.843 (0.001) & 0.478 (0.011) & 0.490 (0.013) & 0.473 (0.010) & 0.476 (0.010) \\
\bottomrule
\end{tabular}
\end{adjustbox}
\end{table}

\section{Application to ADHD rsfMRI Data}\label{sec:application}
Attention-deficit/hyperactivity disorder (ADHD) has been associated with altered resting-state functional magnetic resonance imaging (rsfMRI) connectivity within and between the default mode, frontoparietal and salience networks and with the cerebellum, alterations that may contribute to its deficits in attention, executive function and motor control \citep{Castellanos2012, cortese2012toward, konrad2010connectivity, rubia2018cognitive, stoodley2009cerebellum}. We analyze the ADHD-200 data preprocessed by the NeuroBureau Athena pipeline \citep{adhd2012consortium,bellec2017neuro} from the New York University site, with $n_1 = 87$ typically developing children and $n_2 = 90$ children with ADHD. The CC200 functional parcellation \citep{craddock2012whole} divides the brain into $p = 190$ regions of interest (ROIs) with a mean of $117$ voxels (standard deviation $31$), so each region is naturally represented as a distribution over its voxel-level signals, recorded at $172$ time points with a repetition time of $2$ seconds. Two caveats apply. First, neighboring voxels are correlated, so $N_{\min}$ can be read only heuristically, as an effective number of draws smaller than the number of voxels; the sampling model of Section~\ref{sec:sampling} does not cover this dependence, but the procedures are unchanged. Second, as in \citet{li2018nonparametric}, the kernels compare signals at common time points across subjects; since resting-state scans are not time-locked, these comparisons are driven mainly by the amplitude and spread of the signals, which our representation is designed to capture, rather than by their timing.

\begin{figure}[!t]
    \centering
    \begin{picture}(0,0)
    \put(-20,60){\large (a)}
    \end{picture}
    \includegraphics[width=0.765\textwidth,height = 4.0cm]{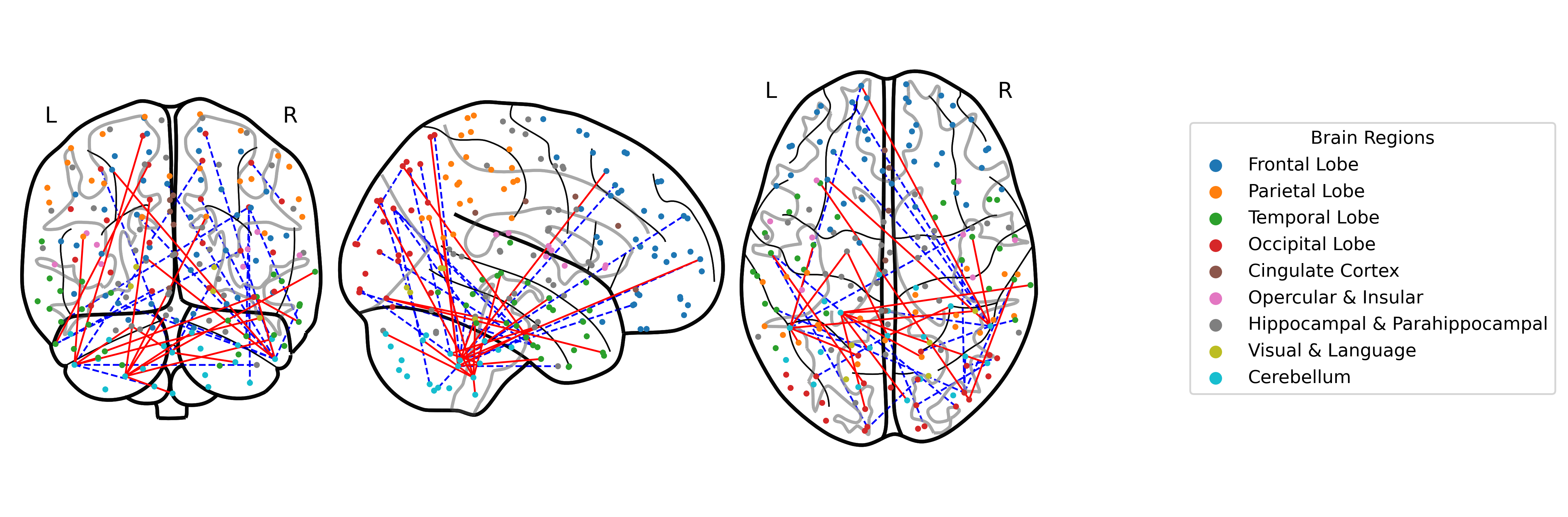}\\
    \begin{picture}(0,0)
    \put(-20,60){\large (b)}
    \end{picture}
    \includegraphics[width=0.765\textwidth,height = 4.0cm]{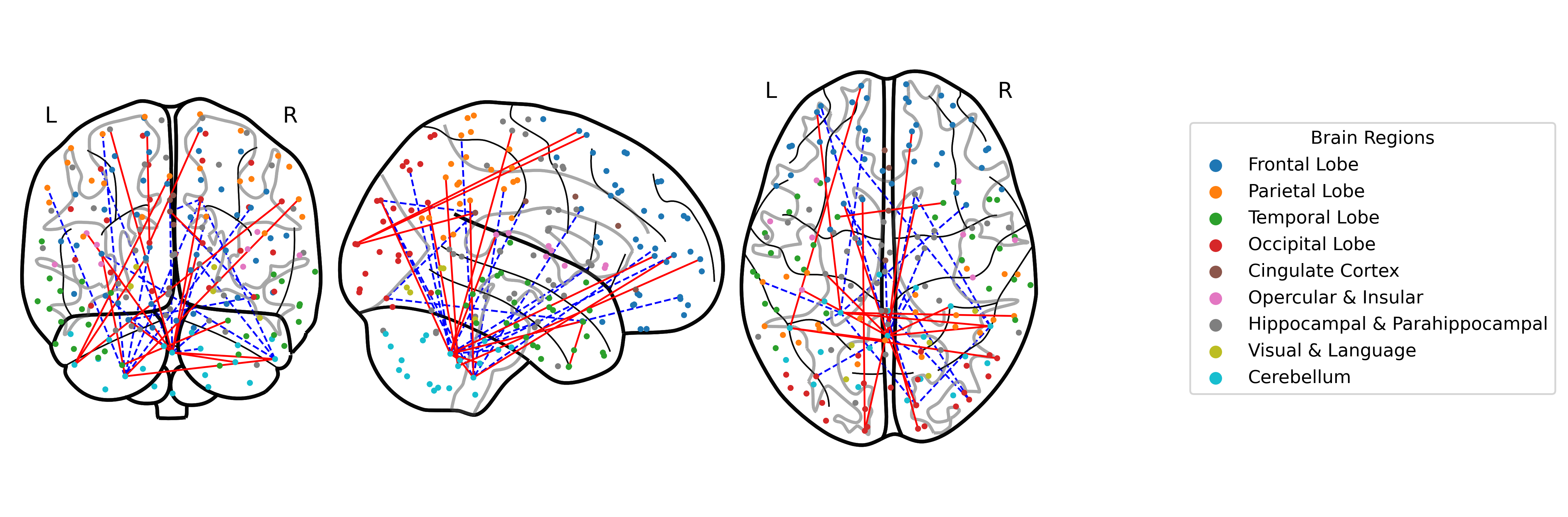}\\
    \begin{picture}(0,0)
    \put(-20,60){\large (c)}
    \end{picture}
    \includegraphics[width=0.765\textwidth,height = 4.0cm]{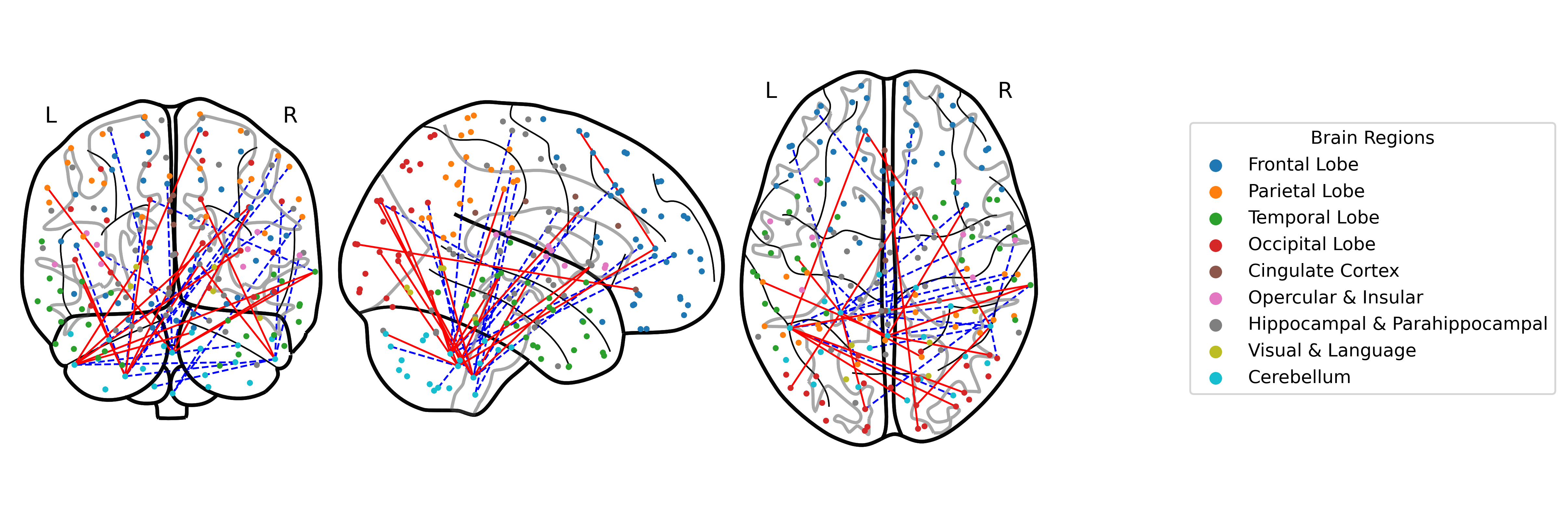}\\
    \begin{picture}(0,0)
    \put(-20,60){\large (d)}
    \end{picture}
    \includegraphics[width=0.765\textwidth,height = 4.0cm]{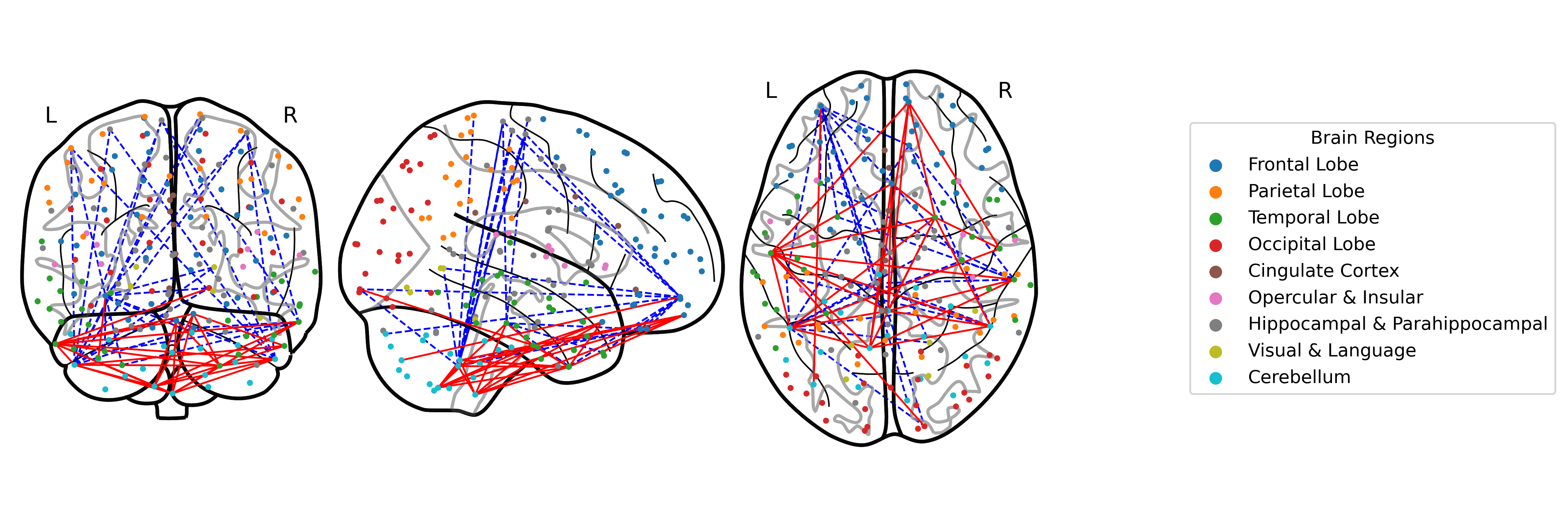}
    \caption{Group differences in connectivity estimated by (a) Hard Thresholding, (b) MARO, (c) MGLASSO and (d) FAPO, shown on a glass brain with nodes colored by anatomical group. Solid red (dashed blue) lines show edges present only in the ADHD (control) group.}
    \label{fig:FMRI1}
\end{figure}

Using each of Hard Thresholding, MARO and MGLASSO, we estimate graphs $\hat{\mathrm{E}}_{\text{ADHD}}$ and $\hat{\mathrm{E}}_{\text{Control}}$ for the two groups, retaining the edges that appear in all $50$ bootstrap replicates for Hard Thresholding and MGLASSO, a stricter cutoff than in Section~\ref{sec:tuning}, and in at least $80\%$ of them for MARO. Figure~\ref{fig:FMRI1} shows the set differences $\hat{\mathrm{E}}_{\text{ADHD}} \setminus \hat{\mathrm{E}}_{\text{Control}}$ (solid red) and $\hat{\mathrm{E}}_{\text{Control}} \setminus \hat{\mathrm{E}}_{\text{ADHD}}$ (dashed blue), with the ROIs colored by nine anatomical groups, labeled ``Brain Regions'' in the legends, adapted from \citet{finn2015functional}; their names, locations and further details are given in the Supplementary Material, and some ROIs in and around the cerebellum are included in all analyses but not drawn. Panel (d) shows the Functional Additive Precision Operator (FAPO) of \citet{li2018nonparametric}, which also targets additive conditional dependence but summarizes each region by its mean trajectory. Calibrated so that each group-specific graph has as many edges as under Hard Thresholding, FAPO yields many more group-difference edges; that is, its two group graphs share fewer edges.

In panels (a)--(c), many ADHD-only edges are incident to a few cerebellar ROIs, from which long-range edges extend to occipital, parietal, temporal and frontal regions. The individual edges differ across the three procedures, but the hub structure is similar; as the procedures share the same kernels and inputs, this agreement is not independent evidence, but it indicates that the hub structure does not depend on the sparse estimation procedure. The pattern is consistent with the inclusion of the cerebellum in models of ADHD \citep{Castellanos2012, stoodley2016cerebellum}, with the altered cerebellar, superior parietal and precuneus connectivity found in the ADHD-200 sample by \citet{tomasi2012abnormal}, with the involvement of the visual and dorsal attention systems \citep{Castellanos2012, cortese2012toward}, and with the cognitive role of the cerebellum and its loops and coupling with association cortex \citep{Ito2008, stoodley2009cerebellum, bostan2013cerebellar, buckner2011organization}, which make the long-range cerebello-cortical edges anatomically plausible; as some cerebellar ROIs are not drawn, the figure, if anything, understates this involvement. In contrast, the ADHD-only edges of FAPO concentrate in the cerebellum and adjacent inferior posterior regions, and its control-only edges spread across frontal and parietal regions; these differences concern regional means, whereas those in panels (a)--(c) can also reflect the within-region distributions. Because reported group differences for ADHD vary across datasets, even from the same site \citep{zhou2019inconsistency}, the specific connections require confirmation in independent samples.

\section{Conclusion}\label{sec:conclusion}
We have developed the distributional additive semigraphoid model (DASG), a framework for graphical modeling of distribution-valued random objects. Through a two-layer kernel construction, we introduce the mean additive precision operator (MAPO) and establish that its vanishing off-diagonal blocks characterize additive conditional independence among distribution-valued nodes under suitable conditions. Our theoretical analysis explicitly accounts for the two sources of sampling error arising from between-subject variation and finite within-distribution sampling. We derive a convergence rate for the MAPO estimator, characterize the interplay between the two sample sizes, and establish graph-selection consistency of the thresholding estimator while allowing the number of nodes $p$ to increase with the number of subjects $n$. In particular, once the minimum within-distribution sample size grows at least as fast as $n$, within-distribution sampling error no longer affects the polynomial order of the convergence rate. Our simulations demonstrate that the proposed approach can recover dependence encoded in distributional features, such as dispersion, that mean-based functional graphical models fail to capture. The application to the ADHD-200 rsfMRI dataset further illustrates the potential of distributional graphical modeling to reveal group-specific connectivity patterns that are not apparent from regional mean trajectories.

{
\bibliographystyle{agsm}
\bibliography{ref}
}
\end{document}